\documentclass[aps,prl,amsmath,amssymb,reprint,superscriptaddress,floatfix]{revtex4-2}
\AtBeginDocument{\def\selectlanguage#1{}}%
\usepackage{graphicx}%
\usepackage{array}[=2016-10-06]%
\usepackage{dcolumn}%
\usepackage{bm}%
\usepackage[hypertexnames=false]{hyperref}%
\usepackage{xcolor}
\usepackage{siunitx}
\usepackage{placeins}
\hypersetup{hidelinks}

\makeatletter
\def\frontmatter@RRAPformat#1{\removelastskip\vspace{7pt}\begingroup\frontmatter@RRAP@format#1\par\endgroup\vspace{-7pt}}
\makeatother

\renewcommand{\eqref}[1]{Eq.~(\ref{#1})}

\newcounter{movie}
\renewcommand{\themovie}{S\arabic{movie}}
\newcommand{\movie}[1]{\refstepcounter{movie}%
  \noindent\textbf{Movie \themovie.}\space#1\par\bigskip}

\begin{document}

\title{Hydroelastic retardation of ultrafast impacts on soft floating films}

\author{Lei Yi}
\affiliation{Department of Physics, University of Massachusetts, Amherst, Massachusetts 01003, USA}
\affiliation{Department of Mechanical Engineering, Tufts University, Medford, MA 02155, USA}

\author{Suraj Ravindran}
\affiliation{Department of Aerospace Engineering and Mechanics, University of Minnesota, Minneapolis, MN 55455, USA}

\author{Domenic McArthur}
\affiliation{Department of Physics, University of Massachusetts, Amherst, Massachusetts 01003, USA}

\author{Anupam Pandey}
\thanks{\href{mailto:vmathai@umass.edu}{vmathai@umass.edu}; \href{mailto:apande05@syr.edu}{apande05@syr.edu}}
\affiliation{Department of Mechanical \& Aerospace Engineering, Syracuse University, Syracuse, NY 13244, USA}
\affiliation{Department of Physics, Syracuse University, Syracuse, NY 13244, USA}

\author{Varghese Mathai}
\thanks{\href{mailto:vmathai@umass.edu}{vmathai@umass.edu}; \href{mailto:apande05@syr.edu}{apande05@syr.edu}}
\affiliation{Department of Physics, University of Massachusetts, Amherst, Massachusetts 01003, USA}
\affiliation{Department of Mechanical \& Industrial Engineering, University of Massachusetts, Amherst, Massachusetts 01003, USA}

\date{December 26, 2026}

\begin{abstract}
Impacts on thin films floating on a liquid have been studied in contexts ranging from capillary wrinkling and droplet encapsulation to hydroelastic wave propagation. Thus far, however, the impact duration has remained long compared to the time an elastic wave takes to reach the edge of the film. Here we reverse this ordering for a spherical projectile impacting an ultra-soft, thin, floating membrane. Inverting this hierarchy of time scales gives rise to rich new phenomenology: we measure extreme, localized stretching of the membrane, with elastic strains exceeding 600\% and an apparent $2/5$ power law for propagating wavefront dynamics, followed by efficient absorption of the impact energy and rebound of the projectile. We propose a generalized Rayleigh--Plesset model incorporating the hyperelastic hydrodynamic response of the membrane during water entry. An energy budget analysis reveals that the projectile's kinetic energy is first stored elastically and then released in the fluid during recoil of the membrane. These findings identify a soft, stretchable film as a tunable, ultrathin cushion, with implications for interfacial hydrodynamics and air--water impacts.
\end{abstract}

\keywords{water entry, hyperelastic membrane, elastic waves, impact mitigation, hydroelasticity}

\maketitle

\begin{figure*}[!htbp]
	\centering
	\includegraphics[width=\linewidth]{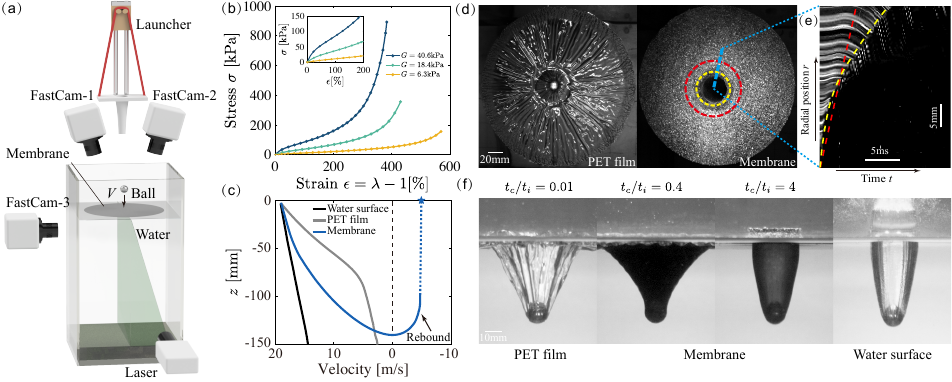}
\caption{Morphodynamics of floating, ultrasoft membranes under fast impact.
(a) Experimental schematic: stainless-steel sphere impacts a floating, stretchable membrane.
(b) Stress-strain relation for the hyperelastic membrane material. Inset shows a zoomed-in view of the same data, for $\epsilon$  in the range  0--200\%. (c) Depth $z$ vs. projectile velocity for an inextensible sheet (gray), ultrasoft membrane (blue), and bare water impact (black).
(d) Top views: A PET film at 1.5 ms (left) and a membrane sheet at 4.7 ms (right) at impact speed $V=19$ m/s and ball radius $R_b=6.35$ mm; dashed lines mark longitudinal (red) and transverse (yellow) fronts (same scale bar).
(e) Space--time diagram along the radial line in (d): longitudinal front at $c\simeq 4.8$ m/s and transverse front with speed $\sim t^{-1/3}$.
(f) Cavity shapes for increasing time-scale ratio $t_c/t_i$ when the projectiles reach a comparable depth. For $t_c/t_i\gg1$ the cavity approaches classical water entry behavior.}

	\label{fig_ball_dynamics}
	\vspace{-.4cm}
\end{figure*}

Anyone who has skipped a stone across a pond knows that an oblique impact can make the stone rebound repeatedly along the surface, whereas releasing the same stone vertically causes it to sink immediately~\cite{clanet2004secrets, truscott2014}.
Similar dynamics arise over a wide range of length scales in nature and technology~\cite{truscott2014water, abrate2011hull}: Plunge-diving seabirds fold their wings to penetrate the water with minimal splash and reduced impact forces~\cite{garthe2000pursuit,chang2016seabirds,pandey2022slamming}, while high-diving athletes adopt streamlined postures for smooth water entry~\cite{harrison2012forces, jones2017competitive, guillet2020hydrodynamics}. In contrast, the basilisk lizard exploits the formation of an air cavity and reactive slamming forces from rapid foot strikes to support its weight and ``walk'' on water~\cite{glasheen1996hydrodynamic}, while sea-plane floats and high-speed planing hulls experience impulsive ``slamming'' loads during oblique re-entry that generate large forces preventing submersion~\cite{abrate2011hull,von1929impact}.

In these examples, a substantial retardation or rebound during water entry was achieved through blunt-body slamming wherein contact is distributed over a large effective area of the liquid interface -- as in the foot slaps of the basilisk lizard or the impact of planing boat hulls. If instead, a compact smooth projectile such as a rigid sphere impacts at a high speed ($\sim \mathcal{O}(1-10)$ m/s)  it smoothly penetrates the interface, largely unimpeded~\cite{mathai2015impact,yi2021water,aristoff2009water}, leaving a trailing splash and air cavity as it descends. This raises a fundamental question: Can a minimally modified air-water interface arrest a fast, heavy projectile during water entry?

In this work, we show that an ultrasoft, thin floating sheet can arrest and even rebound a fast, heavy projectile (e.g. a centimeter-sized tungsten carbide sphere, impacting a pool of water at 20 m/s) when the impact duration or time is shorter than the time for an elastic wave to reach the sheet's edge. Strikingly, the same sheet lets the projectile sink when the impact duration is extended.
This fast-impact regime also unlocks distinct impact phenomenology compared to the slower impacts studied so far~\cite{courbin2006impact,vermorel2009impacts,duchemin2014impact,vandenberghe2016impact,box2019dynamics,o2020impact}. We observe extreme localized material stretching and disturbance propagation slower than what a balance of film tension and fluid inertia predicts. We combine high-speed digital image correlation (DIC) with particle image velocimetry (PIV) to resolve this hydroelastic coupling. A hyperelastic variant of the Rayleigh-Plesset equation~\cite{bergmann2009bubble} captures the cavity shape and the early-time propagation of the wavefront. We discuss how fast impacts might  facilitate an efficient partitioning of impact energy in elastic stretching, enabling the arrest and rebound of an inertial projectile.

\begin{figure*}[!htbp]
	\centering
	\includegraphics[width=0.87\linewidth]{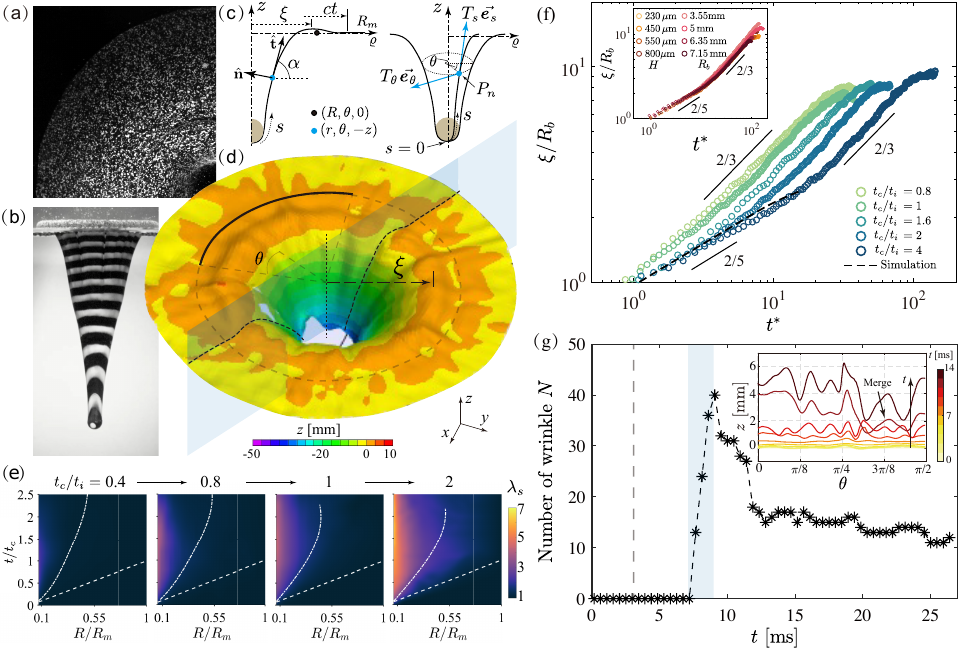}
	\caption{Nonlinear deformation and hydroelastic waves on the membrane.
(a) Speckle pattern used for stereo-DIC. (b) Side view showing deformation of concentric circles on the membrane underside. (c) Definition of kinematic variables for membrane deformation and cavity geometry.
(d) Representative 3D DIC reconstruction of the membrane profile.
(e) Meridional stretch maps $\lambda_s(R/R_m,\,t/t_c)$ for increasing $t_c/t_i$.
(f) Transverse wavefront position $\xi/R_b$ vs. $t^{\ast}$ for increasing $t_c/t_i$ ($H=450\,\mu$m, $R_b=6.35$ mm). Here $t^{\ast}=tV/R_b + C_{0}$ and $C_{0} = (2 \tan\alpha_0 )/5 \approx 1$ is a constant insensitive to variations in ball size, membrane thickness, and elastic properties in the current experiments. Note that the time starts when the equator of the ball crosses the interface.
Inset: normalized wavefront collapse across various membrane thicknesses and ball sizes, at $t_c/t_i = 4$. The change of membrane thickness here corresponds to spanning a range of bending moduli, $B=2.56\times10^{-8}$--$1.08\times10^{-6}$ J.
(g) Number of wrinkles $N(t)$ on the material circle at $R=0.6R_m$ (marked in (d)); blue band: wrinkle onset; gray dashed line: arrival of the longitudinal front. Inset: out-of-plane profile $z(t)$ along one quadrant (black line in (d)); arrows show wrinkles form, grow and merge in time.}
	\label{fig_profile}
	\vspace{-.4cm}
\end{figure*}

\noindent
{\it Water-impact experiments:} The experiments were performed in a glass tank with internal dimensions $\SI{400}{mm} \times \SI{400}{mm} \times \SI{650}{mm}$, filled with water to a depth of 430 mm {(Fig.~\ref{fig_ball_dynamics}a)}. A circular silicone membrane  of radius $R_{m} = \SI{100}{mm}$, thickness $H$ ranging from $\SI{230}{\micro m}$ to $\SI{800}{\micro m}$, and density $\rho_{m} = 1.06 \times 10^{3}\SI{}{kg/m^{3}}$ was carefully floated on the water surface. The hyperelastic membranes were cast from a two-part silicone rubber (Smooth-On) by varying the thinner fraction; the shear modulus $G$ was tuned over the range  6.3--40.6 kPa (see {Supplemental Material~\cite{supp}, Sec.~\mbox{\ref{sec:material}}}).
Even at moderate stretches, the membrane exhibits pronounced nonlinearity and strain stiffening, behavior that is well-described by the two-parameter Gent model~\cite{gent1996new,ogden1997non, horgan2015remarkable,das2020nonlinear,mathai2023shape} (see Fig.~\ref{fig_ball_dynamics}(b) and {Supplemental Material, Sec.~\mbox{\ref{sec:material}}}).
The material density is comparable to that of water, and a stainless steel sphere of mass density $\rho_b = {7.8}\times 10^3$ \SI{}{kg/m^3} and radius $R_{b}$ ranging from $\SI{3.55}{mm}$ to $\SI{7.15}{mm}$ was used. The projectile was launched by a custom slingshot launcher, providing reproducible impact velocities in the range $V=5-20$ m/s (see Fig.~\ref{fig_ball_dynamics}a and {Supplemental Material, Sec.~\mbox{\ref{sec:launcher}}}).
The membrane kinematics and the induced flow field surrounding it were captured simultaneously using stereoscopic digital image correlation (3D-DIC) on a speckled membrane surface and time-resolved particle image velocimetry (PIV)~\cite{stamhuis2014pivlab} in the liquid around the membrane-liquid interface, respectively.

The act of introducing a highly extensible membrane at an air-water interface fundamentally modifies the water-entry dynamics. Figure~\ref{fig_ball_dynamics}c plots the velocity profiles of a projectile entering (i) bare water (in black), (ii) an interface covered by a thin, nearly inextensible floating polyester (PET) film of 30 $\mu$m thickness (in gray), and (iii) an ultra-soft silicone membrane (in blue), all at the same impact velocity. Neither the bare water impact nor the impact on the PET sheet effectively arrests the impact momentum, i.e., the ball continues to sink. In contrast, the membrane sheet makes the projectile come to a complete rest and later rebounds it upwards {(Movies S1 \& S2)}. Because the films are strongly nonlinear and highly stretchable, their local longitudinal (in-plane) wave speed depends on stretch (Supplemental Material, Sec.~\mbox{\ref{sec:longwave}}). To leading order, we approximate this speed by the wave speed in unstretched film, $c=\sqrt{4G/\rho_m}$, giving an estimate of the time $t_c=R_m/c$ for the longitudinal wave to reach the membrane's edge. The ratio of $t_c$ to the impact time $t_i=R_m/V$, over which the projectile penetrates to a depth comparable to the membrane radius, is the relevant dimensionless parameter that describes the response of the system within this regime. Interestingly, $t_c/t_i$ can also be interpreted as an impact Mach number, $\text{Ma}$ $\equiv V/c$, and our interest is the regime where $\text{Ma} \gtrsim 1$.

We present a comparison of cases with $t_c/t_i = 0.01, 0.4$ and $4$ in Fig.~\ref{fig_ball_dynamics}c,d,f. The PET film ($t_c/t_i \ll 1$) shows an initial deceleration following impact. This is primarily attributed to an added mass effect of the accelerating liquid during the initial stage \cite{box2019dynamics}.  The ultrasoft membrane case ($t_c/t_i = 4$), on the contrary, is accompanied by a stronger effective deceleration and rebound than a moderately elastic sheet ($t_c/t_i = 0.4$).
Although in prior works large inertia was reached (moderate to large Weber numbers), the time-scale ratio has remained $t_c/t_i \lesssim 0.5$~\cite{courbin2006impact,vermorel2009impacts,duchemin2014impact,vandenberghe2016impact,box2019dynamics,o2020impact}, and hence they operated in a different regime. 

A top view of the early post-impact behavior is shown in Fig.~\ref{fig_ball_dynamics}d {(Movie S3)}.
Within the first 1--2 ms, the PET film ({\it left}) forms a rapidly propagating radial tensile wave, and a wrinkle field develops behind it due to the inward motion of the sheet.
In contrast, the membrane sheet ({\it right}) exhibits no out-of-plane wrinkles even 5 ms after impact. DIC markers permit a quantitative space--time plot (Fig.~\ref{fig_ball_dynamics}e) taken along the blue radial line of Fig.~\ref{fig_ball_dynamics}d. Two distinct signal branches are observed: a steep, red-dashed branch traces the longitudinal tensile wave moving at the membrane's longitudinal wave speed $c$, while a shallow, yellow-dashed branch corresponds to a transverse disturbance. Remarkably, for $t_c/t_i>1$, the transverse strain branch leads the response for a substantial part of the impact process, with the sphere having already penetrated $\sim 15$ sphere radii deep into the pool. This creates a localized, slowly expanding region of extreme stretching. The key mechanics at play, enabling this efficient dynamic energy exchange, will be shown in the following sections.

 We begin by tuning the shear modulus of the membrane, which allows us to vary $t_c/t_i$ from 0.4 to 4, as shown in Fig.~\ref{fig_ball_dynamics}f {(see also Movie S4)}.
For $t_c/t_i<1$ the cavity remains concave and follows the membrane indentation, indicating a more resistive response, whereas for $t_c/t_i>1$, the cavity adopts a convex shape characteristic of a more compliant response (resembling cavity shapes in classical water entry). We resolve the sheet's full deformation field at $t_c/t_i = 4$ by combining stereoscopic DIC with synchronized high-speed side-view imaging. The membrane's upper surface was coated with a random speckle pattern (Fig.~\ref{fig_profile}a), while concentric circles were painted on the membrane's underside (in contact with water) which were visible in the side-view camera (Fig.~\ref{fig_profile}b). The DIC field can be used to generate an axisymmetric reference-current configuration map, as shown by the variables in Fig.~\ref{fig_profile}c. A representative 3D reconstruction of the membrane's deformed shape is shown in Fig.~\ref{fig_profile}d {(see also Movie S5)}. Within the conical region around the impact, the membrane gets extremely stretched and we can accurately extract the local strains in this cone from the concentric ring pattern. A two-dimensional map of meridional stretch $\lambda_s=\partial s/\partial R$, as $t_c/t_i$ is increased from 0.4 $\to$ 2 is shown in Fig.~\ref{fig_profile}e.  It is easy to appreciate how the meridional strain on the membrane ($\varepsilon_s = \lambda_s -1$), a measure of the energy stored, grows super-linearly with $t_c/t_i$, with peak strains as high as around 600\% (or $\lambda_s \approx 7$) and spreads across the entire conical region  for $t_c/t_i = 2$.  In normalized time units, $t/t_c$, the duration of continued membrane stretching is much longer for the $t_c/t_i = 2$ case compared to the $t_c/t_i = 0.4$ case, which is critical to the observed regime transition (see {Supplemental Material, Sec.~\mbox{\ref{sec:strain}} and Fig.~\mbox{\ref{fig_SM_strain}}c} showing a non-normalized plot). The peak meridional stretch at $t_c/t_i = 2$ is roughly three times that at $t_c/t_i = 0.4$, reaching $\lambda_s\simeq 7$.

 Unlike the slow-impact regime, where impact resistance is associated with a broader concave deformation, the softer membrane in the fast-impact regime responds more compliantly while concentrating much larger stretching near the impact region.
 In the limit $t_c/t_i \gg 1$, extreme stretching is expected to develop within this localized deformed region.
 These observations also support the need for a nonlinear, hyperelastic constitutive description to capture the large deformation regime and cavity dynamics.

\noindent
{\it Interfacial wavefronts and membrane deformation fields:} As seen earlier in Fig.~\ref{fig_ball_dynamics}e, important mechanistic differences emerge when $t_c/t_i>1$, namely in the relative propagation of the elastic wavefronts and in the delayed relaxation of the membrane, marked by the appearance of the out-of-plane wrinkles. Figure~\ref{fig_profile}f compiles the propagation of the transverse wavefront position $\xi/R_b$ versus the nondimensional time $t^{\ast}=tV/R_b + C_{0}$ for increasing $t_c/t_i$. Here $C_{0} = (2 \tan\alpha_0 )/5 \approx 1$ is a constant related to the effective contact angle $\alpha_0$ between the membrane and the ball (details in {Supplemental Material, Secs.~\mbox{\ref{sec:RP}} and \mbox{\ref{sec:transverse}}}).

For $t_c/t_i<1$, it has been shown that the wavefront follows $\xi \sim t^{2/3}$ -- due to liquid inertia balanced by a constant in-plane membrane tension, analogous to inertio-capillary waves~\cite{vella2007surface,duchemin2014impact,vandenberghe2016impact}.
  For $t_c/t_i>1$, however, a markedly slower front propagation is observed, with an exponent closer to $\xi = \mathcal{A} {t^{\ast}}^{2/5}$ before it eventually crosses over to the $2/3$ scaling at late times.  The prefactor, $\mathcal{A}$, of the $2/5$ scaling is unaffected by a change in membrane thickness and {hence} its bending modulus. Over a 42-fold change in bending modulus, the prefactor remains unchanged {(Fig.~\ref{fig_profile}f inset)}. Thus, a flexural (bendo-capillary) origin of the scaling seems unlikely~\cite{domino2018dispersion} and, instead, we propose a hydrodynamic one (for the $t_c/t_i = 4$ case in Fig.~\ref{fig_profile}f and {Supplemental Material, Sec.~\mbox{\ref{sec:transverse}}}). Likewise, $\mathcal{A}$ is insensitive to the ball size (same inset), consistent with a wavefront whose dynamics is governed by liquid inertia rather than the sheet's properties.

Much later in time, the sheet undergoes a secondary instability in which circumferential wrinkles form. Wrinkles first appear at $t\simeq 10$ ms, at a time comparable to the time at which the propagation law transitions to the $\xi\sim t^{2/3}$ regime. The number of wrinkles rises rapidly to $N \approx 40$, after which it decays slowly as neighboring folds merge (Fig.~\ref{fig_profile}g and inset). The onset and subsequent evolution of {wrinkles can be estimated from the meridional and hoop tensions for the Gent model} (see {Supplemental Material, Sec.~\mbox{\ref{sec:wrinkles}}} and Refs.~\cite{patil2016instabilities, fu2019modeling}).
It is worth noting that the wrinkles nucleate only after the projectile has nearly reached its maximum penetration depth (Fig.~\ref{fig_profile}g). To capture the cavity and wavefront dynamics up until this stage, we propose a generalized Rayleigh-Plesset (RP) model.

\begin{figure}[!tbp]
	\centering
    \includegraphics[width=0.95\linewidth]{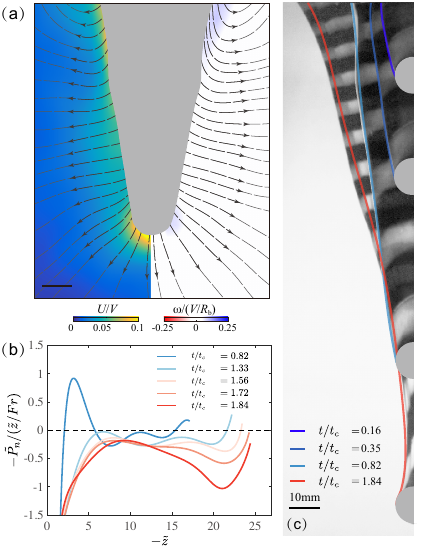}
\caption{Shape and flow around the elastic cavity.
(a) PIV of the cavity flow: left, streamlines overlaid on velocity magnitude; right, streamlines overlaid on vorticity.
Scale bar: $\SI{10}{mm}$.
(b) Relative importance of membrane loading vs. hydrostatics, $-\tilde{P}_n/(\tilde{z}/Fr)$, vs. depth $-\tilde{z}=-z/R_0$ at selected times.
(c) Cavity shapes predicted by integrating \eqref{eq_cavity_wall1} compared with experimental profiles at different times.
}
	\label{fig_RP}
	\vspace{-.4cm}
\end{figure}

\noindent
{\it Hyperelastic Rayleigh-Plesset:} The classical RP equation for axisymmetric cavities describes the evolution of a water-air interface during water entry, where surface tension enters the equation through a capillary pressure~\cite{bergmann2009bubble,bergmann2009controlled,yi2021water}. The axisymmetric cavity shape and potential flow around it allow us to integrate the Euler equation along the radial direction, from the interface ($\varrho=r$) to a position far from the cavity ($\varrho=\varrho_{\infty}$) at some height $z$ to reach
\begin{equation}
\left( \frac{\partial \phi}{\partial t} + \frac{1}{2} \nabla \phi \cdot \nabla \phi \right) \Big|_{\varrho=r} = \frac{P_r - \rho_{w} g z}{\rho_{w}}.
\label{eq_boundary_condition1}
\end{equation}
Here $P_r$ is the pressure jump across the interface due to the membrane tension, so \eqref{eq_boundary_condition1} serves as a dynamic boundary condition that directly links the fluid loading to the membrane's in-plane stresses.
Note that we denote the liquid radial coordinate by $\varrho$ to distinguish it from the membrane coordinate $r$; the liquid--membrane interface is then located at $\varrho=r$.

In our system, however, the membrane's in-plane tension varies both spatially and in time; this inhomogeneity qualitatively alters the cavity's shape and dynamics. We track a material point that travels from $(R, \theta, 0)$ in the undeformed, flat reference state to $(r,\theta, z )$ on the deformed surface. We parameterize the meridian by its arclength $s$ measured from the apex (Fig.~\ref{fig_profile}c), and introduce the local tangent $\hat{\mathbf{t}}=\cos\alpha\,\hat{\mathbf{e}}_{\rho}+\sin\alpha\,\hat{\mathbf{e}}_{z}$ and normal $\hat{\mathbf{n}}=-\sin\alpha\,\hat{\mathbf{e}}_{\rho}+\cos\alpha\,\hat{\mathbf{e}}_{z}$; the local slope $\alpha$ is defined by $\partial r/\partial s =\cos\alpha$. The nonlinear material response is encoded in the connection between the stretches and the in-plane tensions $T_s$ and $T_{\theta}$. As given by the two-parameter incompressible Gent model \cite{das2020nonlinear,mathai2023shape}, the tensions in the $s$ and $\theta$ directions are $T_{s} = G_m h\left( {\lambda_{s}}^2 - 1/({\lambda_{s}}^2 {\lambda_{\theta}}^2) \right)$ and  $T_{\theta} = G_m h\left( {\lambda_{\theta}}^2 - 1/({\lambda_{s}}^2 {\lambda_{\theta}}^2) \right)$, where  $\lambda_s=\partial s/\partial R$,  $\lambda_\theta= r/R$, $h=H/(\lambda_s\lambda_\theta)$ is the local thickness of the deformed membrane and $G_m$ is an effective shear modulus that combines the shear modulus, $G$, and the strain stiffening factor, $J_m$ (see also {Supplemental Material, Sec.~\mbox{\ref{sec:stress}}}). Projecting overall force balance onto $\hat{\mathbf{n}}$ and $\hat{\mathbf{t}}$ then gives two coupled equations~\cite{Yang1971,green1960large,liu2022indentation}
\begin{equation}
\frac{\partial \alpha}{\partial s}T_s+{\sin\alpha\over r}T_{\theta}=P_n,
\label{mem_eq_1}
\end{equation}
\begin{equation}
\frac{\partial T_s}{\partial s}+{\cos\alpha \over r}\left(T_s-T_{\theta}\right)=P_t,
    \label{mem_eq_2}
\end{equation}
where $P_n$ and $P_t$ are the normal and tangential components of the pressure acting on the membrane.
Two characteristics greatly simplify our analysis: the cavity is slender and its meridional angle $\alpha(s)$ remains close to $\pi/2$. Particle image velocimetry (PIV) measurements of the underwater flow reveal that the nature of the flow is primarily radial (see Fig.~\ref{fig_RP}a); thus we may simplify $\hat{\mathbf{n}}\simeq -\hat{\mathbf{e}}_{\rho}$ and $\hat{\mathbf{t}}\simeq \hat{\mathbf{e}}_{z}$ and consequently, $P_n\simeq -P_r$, while neglecting the much smaller tangential component $P_t\simeq 0$.
Thus, \eqref{mem_eq_1} and \eqref{mem_eq_2} combine into a scalar relation, which after rearrangement gives
\begin{equation}
2T_s\kappa_m+\tan\alpha{\partial T_s\over \partial s}=-P_r,
\label{LP1}
\end{equation} where $\kappa_m=({\partial \alpha\over \partial s}+{\sin\alpha\over r})$ represents the mean curvature of the cavity, and the terms on the {\it left-hand side} represent capillary-like and Marangoni-like pressures that arise from the spatially inhomogeneous membrane tension field.
Note that membrane inertia is neglected in the above equations as it is much smaller than fluid inertia, with $\Gamma=\rho_m H \ddot{r}/ (\rho_f R_b \ddot{r}) \simeq 10^{-2}$.

The PIV analysis also shows that the flow field is nearly irrotational, as shown by the vorticity field in the right-half of Fig.~\ref{fig_RP}a. From the continuity condition, the radially moving flow field, $U_{\varrho}(\varrho,t)$, should satisfy $\partial(\varrho U_{\varrho})/\partial\varrho=0$.
Combining this with the kinematic condition at the cavity wall, $U_{\varrho}(\varrho = r,t)=\dot{r}(t)$, leads to $U_{\varrho}=r\dot{r}/\varrho$, and a velocity potential of the form: $\phi = r \dot{r} \ln \left(\varrho/\varrho_{\infty}\right)$ for $r < \varrho < \varrho_{\infty}$ ~\cite{besant1859treatise,Rayleigh01081917}, where $\varrho_{\infty}$ is a function of time and can be estimated as $\varrho_{\infty} \approx 2.7 r$ by considering the kinetic energy of the radial motion of the liquid layer near the interface~\cite{duclaux2007dynamics,aristoff2009water}.

Incorporating these and nondimensionalizing the length and time scales by $R_b$ and $R_b/V$, respectively, \eqref{eq_boundary_condition1} reduces to
\begin{equation}
 \frac{3}{2} \dot{\tilde{r}}^2 + \tilde{r} \ddot{\tilde{r}}  = -\tilde{P}_r + \frac{1}{Fr} \tilde{z}.
 \label{eq_cavity_wall1}
\end{equation}
where $\tilde{P_{r}} = P_{r} / (\rho_{w} V^2)$ is the dimensionless pressure term due to the membrane tension, and $Fr = V^2/(g R_b)$ is the Froude number. At each $\tilde{z}$, \eqref{eq_cavity_wall1} can be integrated in time, using the assumption of the initial condition $\tilde{r}(\tilde{t}=0) = 1$ near the equator of the sphere (see {Supplemental Material, Sec.~\mbox{\ref{sec:RP}}}).
 The unknown, $\tilde{P_{r}}$, is readily computed from \eqref{mem_eq_1} using the membrane tension field.
 Results of numerical integration of \eqref{eq_cavity_wall1} are overlaid on the observed cavity shapes in Fig.~\ref{fig_RP}c, confirming good agreement between numerics and experiments.
The differences observed near the water surface, mainly at late times, can be attributed to the fact that the vertical flow field cannot be neglected anymore and to minor non-axisymmetry of the impact that gets amplified at later times.

The ratio of the membrane-tension term $\tilde{P}_n$ to the hydrostatic-pressure term $\tilde{z}/Fr$ in Fig.~\ref{fig_RP}(b) shows that the tension in the material becomes increasingly important as the deformation evolves, particularly near the cavity neck close to the impact region.
Interestingly, the collapse of the underwater membrane cavity is observed near the neck (see {Supplemental Material, Sec.~\mbox{\ref{sec:waterentry}} and Fig.~\mbox{\ref{fig_SM_impact_vs_water_entry}}}), resembling pinch-off in free-surface water entry~\cite{duclaux2007dynamics,aristoff2009water}.
The present model cannot capture this pinch-off because the tension diverges as $r \to 0$, whereas experimentally, neck wrinkles relax the hoop stress and enable pinch-off.

Notably, the numerical solution of the generalized RP equation [\eqref{eq_cavity_wall1}] for $t_c/t_i>1$ reproduces the 2/5 behavior (black dashed curve in Fig.~\ref{fig_profile}f).
For sufficiently large impact velocities, $Fr \gg 1$ and $\tilde{P_{r}} \ll 1$, the gravitational and membrane-tension terms in \eqref{eq_cavity_wall1} become negligible at shallow depths ($\tilde{z}\rightarrow 0$), reducing the equation to $\frac{3}{2} \dot{\tilde{r}}^2 + \tilde{r} \ddot{\tilde{r}} \approx 0$.
Using the substitution $\tilde{v} = \dot{\tilde{r}}$ and $\tilde{r} \ddot{\tilde{r}} = \tilde{v} d\tilde{v}/d\tilde{r}$, we obtain the cavity radius evolution as $\tilde{r} = \left( 1/C_{0} \right)^{2/5} {t^*}^{2/5}$, where we used the initial conditions $\tilde{r}(0) = 1$ and $\dot{\tilde{r}}(0) = 1/\tan\alpha_0$.
Here, $C_0=(2\tan\alpha_0)/5\approx1$ is a constant set by the effective membrane-sphere contact angle $\alpha_0$, insensitive to ball size, membrane thickness, and elastic properties, and agrees well with the wavefront measured for $t_c/t_i>1$ (Fig.~\ref{fig_profile}(f) and inset; see {Supplemental Material, Sec.~\mbox{\ref{sec:transverse}}}).
We therefore identify the 2/5 exponent as an inertial, energy-conserving similarity~\cite{taylor1950formation}. An alternate explanation can be obtained by considering that the projectile deposits an impulsive energy ($E$) into the liquid; the distributed mass grows as $\rho_w\xi^3$, while the characteristic speed scales as $\xi/t$, giving $E\sim \rho_w\xi^5/t^2$, and hence $\xi\sim t^{2/5}$.

\begin{figure}[!tbp]
	\centering
    \includegraphics[width=0.95\linewidth]{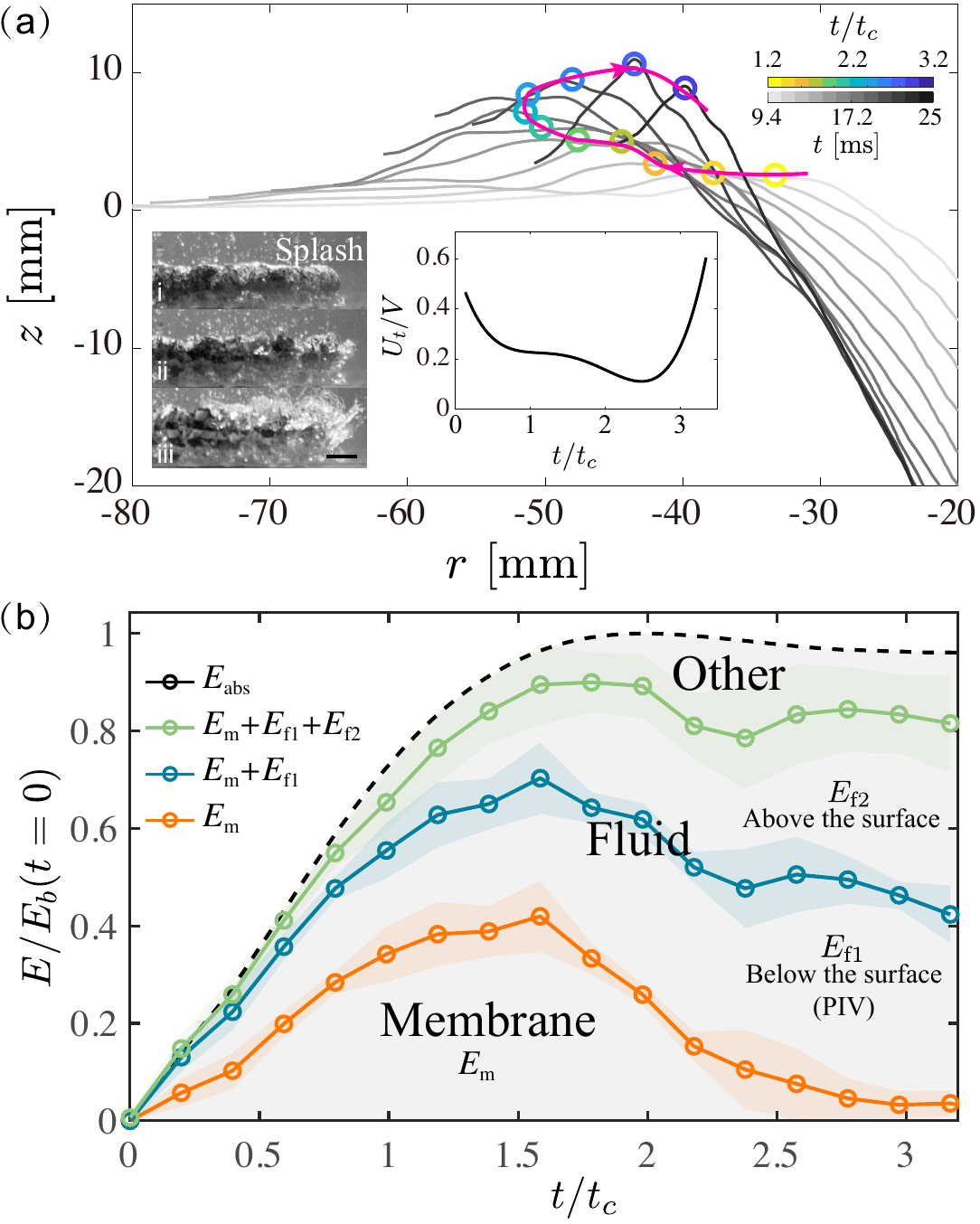}
\caption{Energy budget and membrane recoil.
(a) Membrane recoils at $t_c/t_i=0.8$: transverse wavefront position vs. time (markers) and trajectory (magenta line); left inset: edge recoil and splash (10 mm scale bar, 3.7 ms between frames); right inset: wavefront speed $U_t/V$ vs $t/t_c$.
(b) Energy transfer vs. time, normalized by $E_b(t=0)$: absorbed impact energy $E_{abs}$ (black dashed), membrane strain energy $E_m$ (orange circles), fluid kinetic energy below the surface $E_{f1}$ (blue), and cumulative $E_m+E_{f1}+E_{f2}$ including above-surface kinetic energy (green). The gap to $E_{abs}$ indicates remaining energy.
}
	\label{fig_energy}
	\vspace{-.4cm}
\end{figure}

\noindent
{\it Energy exchange and partitioning:} Although the membrane and wavefront dynamics have been resolved in the fast-impact regime, the precise mechanisms of energy absorption and its partitioning are still unclear. The impact initiates an intricate exchange of momenta and energy between the projectile, the membrane, and the surrounding liquid.
The strain energy stored in the membrane is
$E_m(t)=\int_{0}^{R_m}2\pi R\,H\,\mathcal{W}(R,t)\,\mathrm{d}R$,
where $\mathcal{W}=-\tfrac12 GJ_m\ln\!\bigl[1-(I_1-3)/J_m\bigr]$ may be evaluated from the measured stretch field.
Once the Gent material approaches its locking strain, the membrane strain energy grows sharply due to the strain-stiffening (see {Supplemental Material, Sec.~\mbox{\ref{sec:material}}}).
 After the sphere motion is arrested, the dynamically stretched sheet recoils, imparting part of its stored strain energy to the ball (which rebounds) and  the remainder as kinetic energy of the surrounding fluid. The sudden recoiling of the sheet is evident from observations of the inward motion of the transverse wavefront which are depicted in Fig.~\ref{fig_energy}a. Insets show that the sheet velocity can reach approximately $0.6V$ ($\simeq 6~\mathrm{m/s}$), resulting in a vigorous splash. Figure~\ref{fig_energy}b details the energy partitioning between  the membrane strain energy (in orange), the fluid kinetic energy (in blue) and the splash energy (in green). The strain energy peaks soon after the elastic wave reaches the membrane edge, at $t/t_c \sim 1$. PIV measurements quantify the kinetic energy beneath the original water surface ($E_{\text{f1}}$, blue area in Fig.~\ref{fig_energy}b), but this accounts for only part of the released energy.
The cap-shaped liquid layer above $z=0$ is driven radially inward by the recoiling membrane; modeling it with the wavefront velocity yields a second contribution \(E_{\text{f2}}\).
A substantial fraction of the membrane's strain energy is released as turbulent motion of the liquid near the interface.

In summary, we have shown that an ultrasoft, thin membrane floating on water can arrest and rebound a fast, heavy projectile if the impact timescale is shorter than the time for an elastic wave to reach the edge of the film. Integral to reaching this regime is the material itself: our in-house-cast membranes combine a shear modulus low enough to bring the elastic wave speed down to a few meters per second and an ability to sustain strains as large as $\sim 600\%$ without tearing or visible plastic deformation. Crossing $t_c/t_i \simeq 1$ reorganizes the entire impact response: the cavity inverts from a concave, resistive indentation to a convex shape approaching classical water entry; the transverse wavefront slows from the tensio-inertial $\xi \sim t^{2/3}$ propagation of the slow-impact regime to an inertial, energy-conserving $\xi \sim {t^{\ast}}^{2/5}$ similarity whose prefactor is insensitive to bending modulus and projectile size; and the deformation concentrates into a slowly expanding conical zone where meridional strains reach $\sim 600\%$ and strain stiffening of the Gent-type material comes into play. A generalized Rayleigh--Plesset framework, closed by the spatially inhomogeneous hyperelastic tension field, quantitatively captures both the cavity shapes and the anomalous $2/5$ front propagation. The measured energy budget completes the picture: the projectile's kinetic energy is first locked into membrane strain energy, and, after the elastic wave reaches the membrane edge, is released through a rapid recoil that rebounds the projectile and injects the remainder into the surrounding fluid.

{The fast-impact regime also changes the mode of impact arrest.} Projectile arrest in the slow-impact regime is mostly {geometry-limited}: the retarding force builds quasi-statically as $F_i \sim 2\pi E H z(t)$~\cite{vandenberghe2016impact}. Thus, arresting an inertial projectile in this regime requires a larger {sheet, with the sheet radius} scaling as $R_m \gtrsim \big[{m_b V^{2/3} R_b^{1/3}}/\big({\rho_f^{2/3}(EH)^{1/3}}\big)\big]^{1/3}$ (see {Supplemental Material, Sec.~\mbox{\ref{sec:arrest}}}).  For instance, reducing only the membrane's radius from $R_m = 100$ mm to 70 mm causes a failure to stop a projectile (see Movie S6). In contrast, for $t_c/t_i>1$,  the energy is captured through continuous stretching (and strain stiffening) within the local region near the impact. The arresting capacity is set by the material's stretchability rather than by the sheet's lateral radius. The material must be ``soft'' enough that $t_c$ exceeds $t_i$, as well as resilient enough to survive the resulting large strains (as high as 600\%). The whip-like motion~\cite{goriely2002shape} of the recoiling wavefront (Fig.~\ref{fig_energy}a), reaching speeds comparable to the impact speed, and the vigorous splash that it triggers merit future exploration. Lastly, through indirect observations, we deduced that viscoelastic effects were minor in the experiments reported here. However, a rigorous quantification of viscoelastic dissipation during water impact is outside the scope of the present study.

\vspace{7pt}

\noindent
{\it Data availability:} All study data are included in the article, the Supplemental Material, and Movies S1--S6. Source data and analysis codes are available from the corresponding authors upon reasonable request.

\vspace{7pt}
\noindent
We thank Dominic Vella and Benny Davidovitch for useful discussions. We thank Emily Aslanian for help with the experiments, and Yinxiang Hu for his help on the design of the setup. 
\bibliographystyle{apsrev4-2}
\bibliography{refs_arXiv}

\onecolumngrid
\clearpage

\setcounter{equation}{0}
\setcounter{section}{0}
\setcounter{figure}{0}
\setcounter{table}{0}
\setcounter{page}{1}
\renewcommand{\theequation}{S-\arabic{equation}}
\renewcommand{\thefigure}{S-\arabic{figure}}
\renewcommand{\thesection}{S-\roman{section}}
\renewcommand{\thetable}{S-\arabic{table}}
\setcounter{secnumdepth}{3}

\vspace*{1cm}
\begin{center}
    {\large {\bf SUPPLEMENTAL MATERIAL}}\\[10pt]
    {\bf Hydroelastic retardation of ultrafast impacts on soft floating films}\\[8pt]
    Lei Yi, Suraj Ravindran, Domenic McArthur, Anupam Pandey, and Varghese Mathai
\end{center}
\vspace{0.5cm}

\section*{Supplemental Movies}

Here, $t_c=R_m/c$ is the time for the longitudinal wave, of speed $c=\sqrt{4G/\rho_m}$ (Sec.~\ref{sec:longwave}), to reach the membrane edge, and $t_i=R_m/V$ is the impact time. The dimensionless parameter is written as $t_c/t_i \equiv V/c$. The supplemental movies include:\\

\movie{Impacts on the free air-water surface and on a floating soft membrane ({$t_c/t_i=1.6$}). Impact velocity $V=20~\mathrm{m/s}$ and radius of ball  $R_{b}=6.35~\mathrm{mm}$.}

\movie{Impacts on the same floating soft membranes ($G = 41$~kPa, $c = 12.4$~m/s) with {increasing $t_c/t_i$}, giving {$t_c/t_i = 0.4$, $0.8$, and $1.6$}.}

\movie{Impacts on a floating polyester (PET) film ({$t_c/t_i=0.01$}) and on a floating soft membrane ({$t_c/t_i=1.6$}).
The PET film has thickness $\SI{30}{\micro\meter}$ and radius $\SI{100}{\mathrm{mm}}$. For both cases, impact velocity $V=20~\mathrm{m/s}$ and radius of ball $R_{b}=6.35~\mathrm{mm}$.}

\movie{The comparison of impacts on the PET film and on soft membranes with various shear modulus $G$ to show the effect of  {increasing $t_c/t_i$ from $0.01$ to $4$}.
Impact velocity $V=20~\mathrm{m/s}$ and radius of ball $R_{b}=6.35~\mathrm{mm}$.}

\movie{An example to show the DIC method for characterizing the surface of the deformed membrane.
Here {$t_c/t_i = 1.2$}, impact velocity $V=10~\mathrm{m/s}$, and radius of ball $R_{b}=6.35~\mathrm{mm}$.
}

\movie{An example to show the effect of the radius of the membrane $R_{m}$: the sphere is captured for $R_{m} = 100$~mm and falls through for $R_{m} = 70$~mm. Here $V = 10~\mathrm{m/s}$ and {$t_c/t_i = 0.8$}.
}

\section{Hyperelastic membrane material}
\label{sec:material}
The ultra-soft membranes were fabricated using platinum-based cure silicone (Dragon Skin FX-Pro Shore Hardness 2A, Smooth-On Inc.).
The silicone was mixed in the $1:1$ mass ratio of the two constituent components: Part A, a silicone base, and Part B, a curing catalyst.
To control the material property of the silicone rubber, a thinner component (TC 5005-C, BJB Enterprises Inc.)  was added to the mixture of part A and part B with fractions of $C_{t} = 0\%, 20\%$, and $50\%$ by weight.
The silicone mixture was mixed well and poured on a flat polyethylene terephthalate (PET) sheet, and an adjustable applicator (BEVS 1806B-300, BEVS Industrial Co., Ltd) was used to get a membrane film.
After the membrane cured, a circular shape with the desired radius $R_{m} = \SI{100}{\mathrm{mm}}$ was cut from the membrane film using a laser cutter.
The thickness of the dry membrane film $H$ ranged from $\SI{230}{\micro\meter}$ to $\SI{800}{\micro\meter}$.
Note that, as the thickness is much smaller than the diameter of the membrane ($H/(2R_{m})\leq4\times 10^{-3}$), the bending stiffness can be neglected when compared to the tension in the membrane.
To describe the stress-strain property of the membrane material, we performed the texture analysis.
A sample of the ``dog-bone'' shape of the membrane with gauge length $\SI{75}{mm}$ and width $\SI{6}{mm}$ was cut out using a laser cutter and then measured using a texture analyzer (TA.XT Plus). The membranes show non-linear hyperelastic strain-stress behaviors, and the strain-stiffening is observed for larger stretches (see Fig.~1(b) of the main paper).
Here we introduce the two-parameter Gent model to characterize the non-linear stress-strain behavior of the membrane material~\cite{gent1996new,horgan2015remarkable,das2020nonlinear}.
Under the uniaxial stretch, the stress in the stretch direction for the Gent model is given as
\begin{equation}
\sigma = G_m \left( \lambda - \frac{1}{\lambda^2} \right),
\end{equation}
where the modified shear modulus is \( G_m = G/(1 - (I_1 - 3)/J_m) \), \( G \) is the shear modulus, \( J_m \) is the limiting extensibility parameter (``locking parameter''), and \( I_1=  {\lambda_1}^2 + {\lambda_2}^2 + {\lambda_3}^2 \) is the first invariant of the left Cauchy--Green deformation gradient tensor at incompressible condition.
Here $\lambda_1$, $\lambda_2$, and $\lambda_3$ are the three principal stretches for the uniaxial stretching, and $\lambda_1 = \lambda$, $\lambda_2 = \lambda_3$.
The incompressibility condition $\lambda_1 \lambda_2 \lambda_3 = 1$ gives $I_1=  {\lambda_1}^2 + {\lambda_2}^2 + {\lambda_3}^2  = \lambda^{2} + 2/\lambda$.
Through uniaxial testing, the parameters $G$ and $J_m$ of the membrane can be obtained by fitting the data with the Gent model, which can be used to model the stress-strain behavior of the membrane later.
The results of the fit of the Gent model to the membrane materials are shown in Table~\ref{table_G_Jm}, which are close to the values of similar materials in previous studies~\cite{das2020nonlinear,mathai2023shape}.
Note that the effect of the strain rate on the elastic response of the membrane material is not considered.
\begin{table}[!ht]
\centering
\caption{The properties of the membrane material at different thinner fractions $C_{t}$}
\begin{tabular}{lrrr}
\hline\hline
  & $C_{t} = 0\%$ & $20\%$ & $50\%$ \\
\hline
Shear modulus  $G$ [kPa] & 40.6 & 18.4 & 6.3  \\
locking parameter $J_{m}$ & 26.6 & 35.1 & 58.1 \\
\hline\hline
\end{tabular}
\label{table_G_Jm}
\end{table}

\section{The acceleration of the impactor}
\label{sec:launcher}
\begin{figure*}[!ht]
	\centering
	\includegraphics[width = 0.5\textwidth]{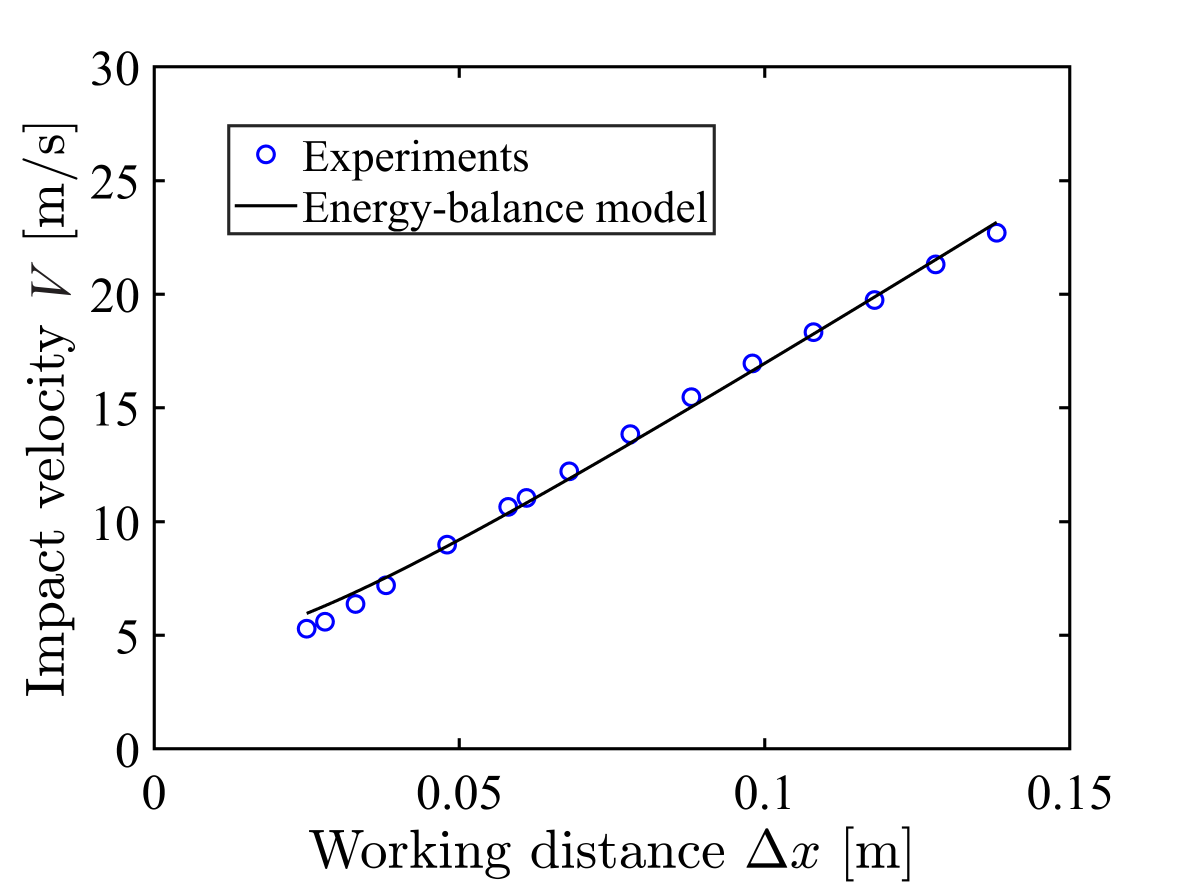}
	\caption{
 The impact velocity $V$ versus the working distance of the launcher $\Delta x$.
 The black solid line shows the prediction of the energy-balance model.
}
	\label{fig_SM_lanucher}
\end{figure*}

The ball is accelerated with a custom slingshot launcher.
The dependence between the impact velocity $V$ and the working distance of the launcher $\Delta x$ is shown in Fig.~\ref{fig_SM_lanucher}.
This can be predicted by an energy-balance model, in which the elastic energy of the stretched launcher $E_e = \frac{1}{2} k {\Delta x}^{2}$ (constant $k$ set by the stiffness of the launcher at small strains) and gravitational energy $E_{g} = mgh_l$, with $h_l$ the launch height, are transferred to the kinetic energy of the ball $E_{k} = \frac{1}{2}m{V}^{2}$.
Thus, we get
\begin{equation}
    V = \sqrt{2gh_l + \frac{k}{m}{\Delta x}^2},
\end{equation}
As the working distance $\Delta x$ is much smaller than the launch height $h_l$, gravitational energy can be considered as almost constant.
For large working distances, the strain energy dominates and gives an almost linear dependence of $V$ on $\Delta x$.

\section{Impact dynamics: water entry vs. membrane}
\label{sec:waterentry}
\begin{figure*}[!ht]
    \centering
    \includegraphics[width=1\textwidth]{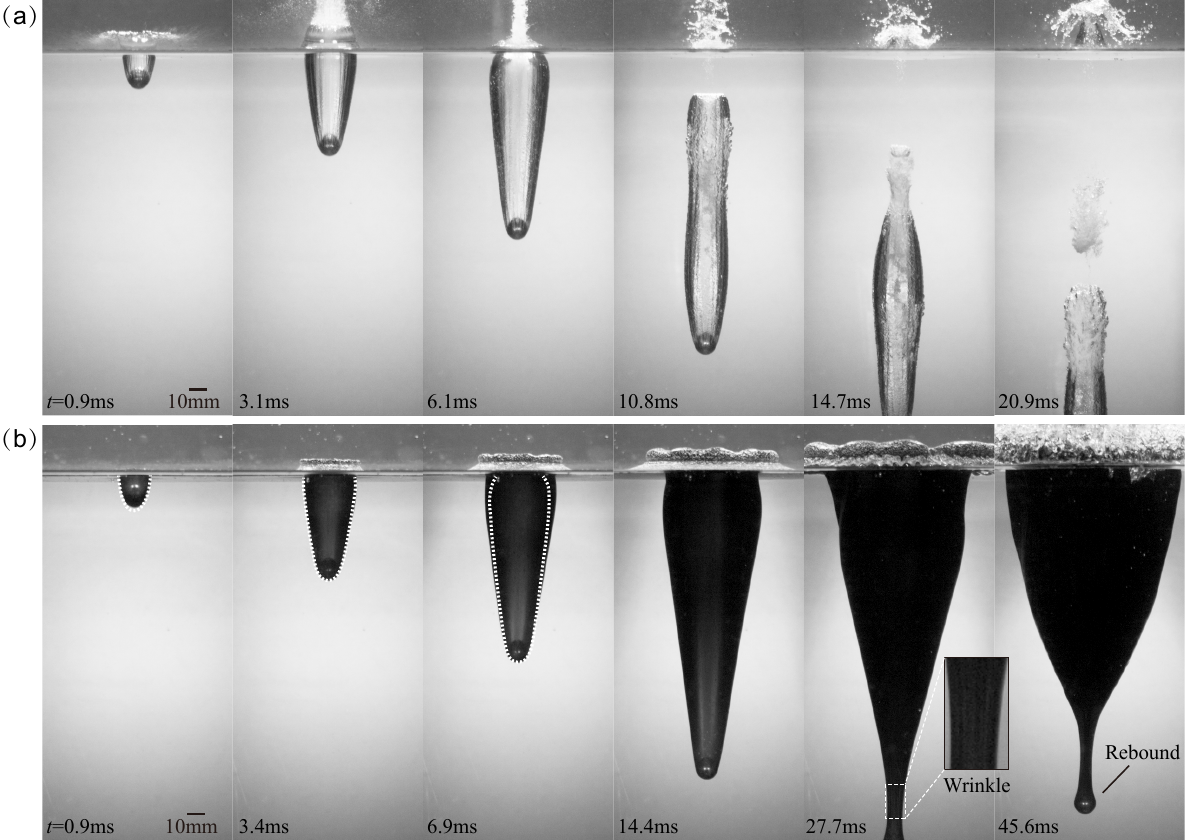}
    \caption{
    The comparison of the impacts on (a) the water surface and (b) the soft membrane ($t_c/t_i = 4$).
    The white dashed lines in (b) denote the profile of the cavity wall in (a).
    For both (a) and (b), the impact velocity is $V=20$m/s, the sphere radius $R_b=6.35$mm.
    The membrane radius is $R_{m}=100$mm, thickness $H=\SI{550}{\micro\meter}$, and thinner fraction $C_{t} = 50\%$.
    The wrinkles appear in the neck part of the cavity and lead to the ``pinch-off'' event.
    }
    \label{fig_SM_impact_vs_water_entry}
\end{figure*}

Fig.~\ref{fig_SM_impact_vs_water_entry} shows the comparison of impacts on the water surface and the soft membrane.
The evolution of the interface profiles in these two processes is similar for short times after impact (see the dashed curves in Fig.~\ref{fig_SM_impact_vs_water_entry}(b)), but the dynamics is found to be very different.
The soft and thin membrane effectively absorbs the impact energy and then releases it into the ball (rebound) and the surrounding fluid.
High-speed videos of a comparable case, at $t_c/t_i=1.6$, can be found in Movie S1.

\section{3D digital image correlation}
\label{sec:DIC}
\begin{figure*}[!ht]
	\centering
	\includegraphics[width = 0.9\textwidth]{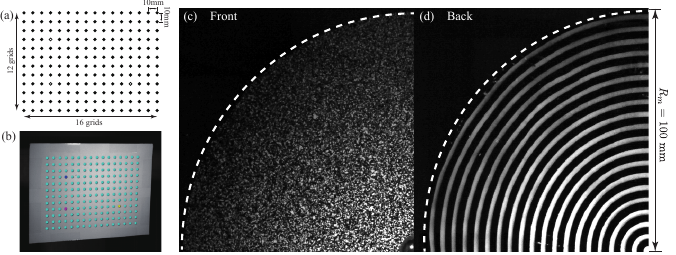}
	\caption{
    (a) The sketch shows the dot-pattern checkerboard used for calibration of the stereo camera system. The checkerboard has $16\times12$ dots with $10\mathrm{mm}$ gap.
    (b) A typical image of a checkerboard used for calibration.
    The checkerboard is rotated and tilted within the field of view (FOV) of both cameras in the 3D DIC system.
    The colored dots in the images mark out the detection results of the grid dots.
    (c) A typical image of a quarter of the membrane with dot-pattern speckles on the front surface.
    The ball with radius $R_{b} = 6.35\mathrm{mm}$ impacts at the center of the membrane.
    (d) The back face of the membrane with circumferential white band patterns.
    The width of the white band is $2\mathrm{mm}$, and the gap is $3\mathrm{mm}$.
}
	\label{fig_SM_DIC}
\end{figure*}
We measured the full-field deformation of the soft membrane impacted by the ball using the high-speed three-dimensional (3D) digital image correlation (DIC).
Two Photron Nova S6 high-speed cameras placed at a stereo angle of $\SI{20}{\degree}$ were used to capture the image of the free surface of the deformed membrane from top view.
The typical recording frame rate is $6400$ fps and the exposure time is set to $50 \mathrm{\mu s}$ to avoid motion blur in high-speed imaging.
The cameras were calibrated by capturing the images of a dot-pattern checkerboard ($16\times12$ dots with gap $10\mathrm{mm}$, see Fig.~\ref{fig_SM_DIC}(a)).
By rotating and tilting the checkerboard within the field of view (FOV) of both cameras, a total of $339$ pairs of calibration images were collected (Fig.~\ref{fig_SM_DIC}(b)).
To facilitate DIC measurement, we applied a high-contrast white random dot-pattern speckle on the top free surface of the membrane using spray painting with an airbrush (Fig.~\ref{fig_SM_DIC}(c)).
Before applying the dot-pattern speckle, a black silicone color pigment (8100 series silicone pigment, BJB Enterprises Inc.) with $2\%$ of total silicone system mass was added to the silicone mixture before the silicone film was applied on the substrate.
The sizes of most speckle dots in the experiments were around $3-7$ pixels, which effectively reduces the noise and aliasing effect~\cite{sutton2009image}.
To reduce the effect of the shadow, 4 LED lights were used for the illumination from the top at different angles.
The DIC results were analyzed using both the commercial software Vic-3D (Correlated Solutions Inc., Columbia, SC) and in-house code.
In addition, to analyze the local stretching in the cone-shaped area of the deformed membrane under water, circumferential white band patterns (band width $2\mathrm{mm}$ and gap $3\mathrm{mm}$) were applied on the back of the membrane by spray painting (see Fig.~2 in the main).
Note that the effect of the painting on the local stretching is negligible as the thickness of the painting is less than $5\%$ of the thickness of the membrane.

\section{Local strain}
\label{sec:strain}
\begin{figure*}[!ht]
    \centering
    \includegraphics[width=0.9\textwidth]{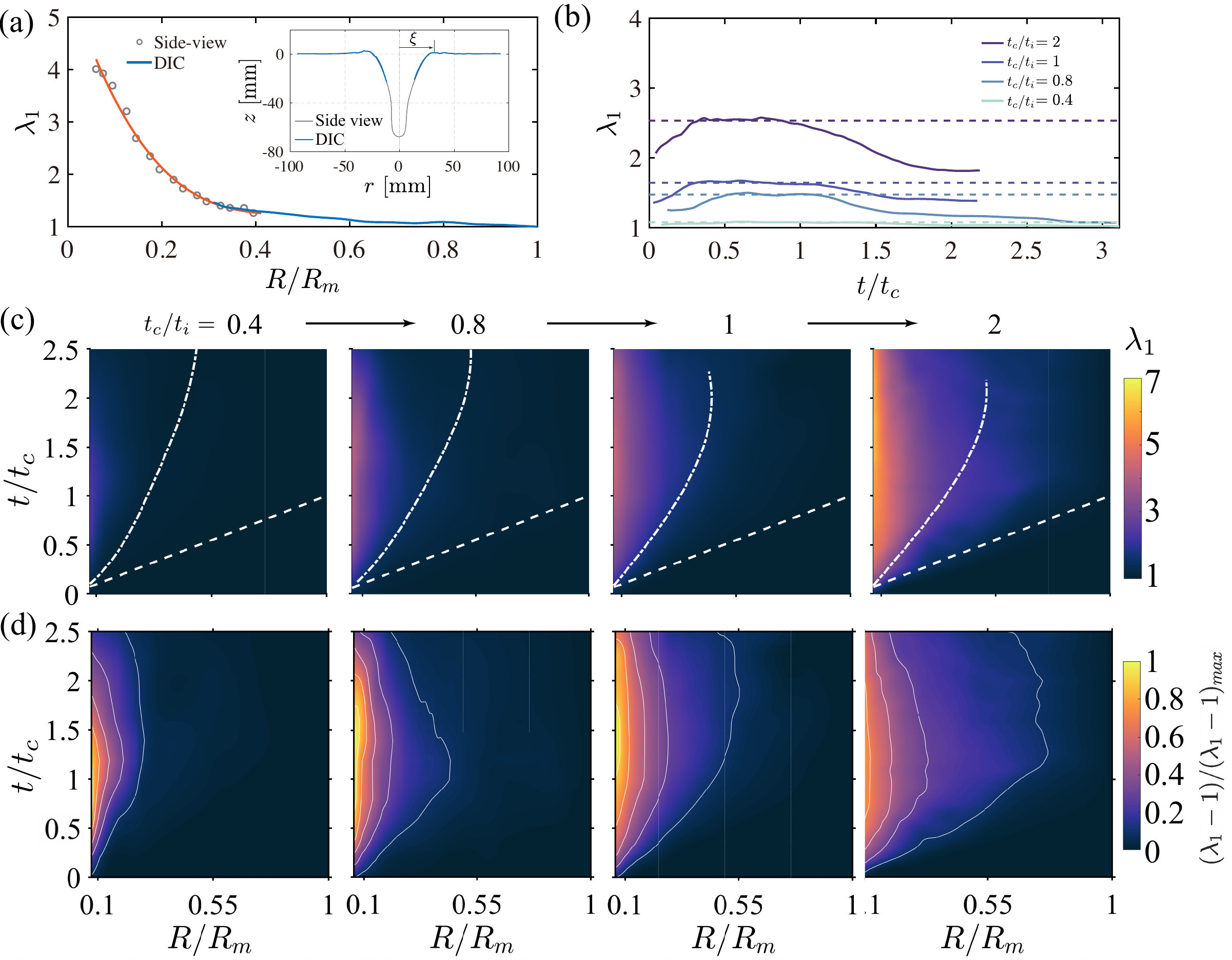}
    \caption{
    (a) A typical comparison of the radial stretch ratio $\lambda_1$ versus radial position $R/R_{m}$ (undeformed frame) between the DIC analysis and the results of side-view pattern recognition.
    The inset shows the agreement of the profile from DIC (blue) to the results from side-view high-speed imaging (gray).
    (b) The local radial stretch at the transverse wavefront versus time for various $t_c/t_i$.
    (c) The space-time map of radial stretch ratio $\lambda_1$ at $t_c/t_i$ ranging from $0.4$ to $2$.
    The dash-dot lines show the fronts of the transverse waves, and the dash lines denote the fronts of the longitudinal waves.
    (d) The space-time map of radial strain $\lambda_1-1$ normalized by the maximum at $t_c/t_i$ ranging from $0.4$ to $2$. The data are the same as in panel (c).}
    \label{fig_SM_strain}
\end{figure*}

Combining the strain results from both the DIC method (top view) and pattern recognition (side view), we are able to obtain the full-field strain of the membrane.
A typical comparison of the radial stretch in Fig.~\ref{fig_SM_strain}(a) demonstrates good agreement between the top-view DIC results and those obtained from side-view pattern recognition.
Fig.~\ref{fig_SM_strain}(c) shows the space-time maps of the radial stretching in the membrane with $t_c/t_i$ ranging from $0.4$ to $2$, where the positions of both the longitudinal and transverse wavefronts are marked out.
Fig.~\ref{fig_SM_strain}(b) shows the radial stretching at the transverse wavefront in different $t_c/t_i$ cases.
The radial stretch $\lambda_1$ is found to be almost constant in the range of time corresponding to the $2/3$ scaling of the radius of the transverse wavefront versus time.
As the strains in the circumferential and thickness directions are usually much smaller than the radial strain, the radial tension in the membrane can be considered to be almost constant, supporting the argument that the $2/3$ scaling is the result of the balance between the local tension in the membrane and the inertial force, that is, an analog to the typical surface tension-driven flow~\cite{duchemin2014impact,vandenberghe2016impact}.

\section{The description of the strain-stress}
\label{sec:stress}
For the deformed membrane impacted by the sphere, the stretch in the membrane can be defined with the three principal stretch ratios: $\lambda_1$, $\lambda_2$, and $\lambda_3$ in the radial, circumferential, and thickness directions, respectively.
With the incompressibility condition $\lambda_1 \lambda_2 \lambda_3 = 1$, we obtain $\lambda_3 = 1/(\lambda_1 \lambda_2)$.
The first invariant \( I_1 \) of the deformation tensor is defined as:
$I_1 = {\lambda_1}^2 + {\lambda_2}^2 + {\lambda_3}^2 = {\lambda_1}^2 + {\lambda_2}^2 + 1/(\lambda_1 \lambda_2)^2$.
As the deformation gradient tensor (\( \mathbf{F} \)) can be written as a diagonal matrix with elements: \( \lambda_{1}, \lambda_{2}, \) and \( 1/(\lambda_{1}\lambda_{2}) \), respectively, we have the following left Cauchy-Green tensor:
\begin{equation}
\mathbf{B} = \mathbf{F} \mathbf{F}^{\text{T}}.
\end{equation}
With the incompressible condition, the Cauchy stress (\( \boldsymbol{\sigma} \)) for the Gent model is given by:
\begin{equation}
\boldsymbol{\sigma} = -p \mathbf{I} + G_m \mathbf{B},
\end{equation}
where \( p \) is the Lagrange multiplier enforcing incompressibility.
With the plane stress condition for the thin membrane, the stress in the thickness direction can be neglected ($\sigma_{33} \approx 0$).
Thus, we obtain the in-plane Cauchy stresses in the radial and circumferential directions:
\begin{equation}
\sigma_{s} = G_m \left( {\lambda_{1}}^2 - \frac{1}{{\lambda_{1}}^2 {\lambda_{2}}^2} \right), ~
\sigma_{\theta} = G_m \left( {\lambda_{2}}^2 - \frac{1}{{\lambda_{1}}^2 {\lambda_{2}}^2} \right),
\end{equation}
which are both true stresses defined in the deformed configuration.

\section{Dynamics of membrane}
\label{sec:membrane}
Here we take the axisymmetric assumption, and as the membrane is thin, the bending rigidity is neglected.
After deformation due to the impact, the membrane element $\rho_{m} H R \text{d}R \text{d}\theta$ at the cylindrical coordinates $(R,\theta,0)$ in the frame of material point (undeformed) moves to the new position $(r,\theta,w)$ in the deformed frame, where $u = r - R$ and $w$ are the radial and vertical displacements, respectively.
The mass conservation reads $\rho_{m} H R \text{d}R \text{d}\theta = \rho_{m} h r \text{d}s \text{d}\theta $.
In the deformed frame, the momentum balance of the membrane element gives:
\begin{equation}
\frac{\text{d} (\rho_{m}h \dot{\mathbf x})}{\text{d} t}
\;=\;
\nabla_{\Gamma}\!\cdot\bigl(\,\boldsymbol{\sigma}h\bigr)
\;+\;
p_m\,\hat{\mathbf n},
\end{equation}
where $\mathbf{x} = (u, 0 , w)$ and $\dot{\mathbf{x}} = \text{d} \mathbf{x} / \text{d} t$ are the displacement and velocity, $\nabla_{\Gamma}$ denotes the surface divergence, $\boldsymbol{\sigma} h$ is the tension in the membrane, and $p_{m}$ is the pressure jump across the membrane, $\hat{\mathbf n}$ is the unit normal vector of the membrane surface.
Here, we investigate the dynamics of the membrane in the curvilinear coordinates.

We parameterize the meridian by its arclength $s$ measured from the apex (see Fig.2c in the main), and introduce the local tangent $\hat{\mathbf{t}}=\cos\alpha\,\hat{\mathbf{e}}_{\rho}+\sin\alpha\,\hat{\mathbf{e}}_{z}$ and normal $\hat{\mathbf{n}}=-\sin\alpha\,\hat{\mathbf{e}}_{\rho}+\cos\alpha\,\hat{\mathbf{e}}_{z}$; the local slope $\alpha$ is defined by $\partial r/\partial s =\cos\alpha$.

The equations in the curvilinear coordinates~\cite{Yang1971,liu2022indentation,goriely2003biomechanical,stoddard2017avian} give
\begin{equation}
k_{s}\,T_{s}+k_{\theta}\,T_{\theta} =P_n,
\label{mem_eq_1_SI}
\end{equation}
\begin{equation}
\frac{\partial T_s}{\partial s}+{\cos\alpha \over r}\left(T_s-T_{\theta}\right)=P_t,
\label{mem_eq_2_SI}
\end{equation}
where $P_n$ and $P_t$ are the normal and tangential components of the pressure acting on the membrane, $k_s = \partial\alpha/\partial s$ and $k_\theta = \sin\alpha/r$ are the two principal curvatures, and $T_{s} = \sigma_{s} h$ and $T_{\theta} = \sigma_{\theta} h$ are the membrane tensions in the normal and tangential directions, respectively.

Here we use the assumption that the inertia of the membrane is negligible in comparison to the inertia of the liquid.
Indeed, if we neglect the small pressure term in the tangential direction ($P_t\simeq 0$), we obtain
\begin{equation}
P_n
    = \left( \frac{\partial\alpha}{\partial s} + \frac{\sin\alpha}{r} \right) T_s \;+\; \tan\alpha\,\frac{\partial T_s}{\partial s}.
\end{equation}
In this expression, $\kappa_m=({\partial \alpha\over \partial s}+{\sin\alpha\over r})$ represents the mean curvature of the cavity, and the terms on the {\it right-hand side} represent capillary-like and Marangoni-like pressures that arise from the spatially inhomogeneous membrane tension field.
Note that the strains are
\begin{equation}
    \lambda_1 = \epsilon_{s} + 1 = \frac{\partial s}{\partial R}, \quad
    \lambda_2 = \epsilon_{\theta} + 1 = \frac{u}{R} + 1 = \frac{r}{R}.
    \end{equation}
where $s$ denotes the curvilinear coordinate along a meridian line, and the angles are $\sin\alpha = {\partial w}/{\partial s}$ and  $\cos\alpha = {\partial r}/{\partial s}$.

\section{The longitudinal wave}
\label{sec:longwave}
We consider the propagation of the longitudinal wave in the region where the angle $\alpha$ is zero and the radial strain $\epsilon_{s} \approx \partial{u}/\partial{R}$.
The in-plane tension in the membrane dominates the dynamics, and the pressure difference across the membrane can be neglected.
Near the wavefront of the longitudinal wave, the in-plane motion gives $\text{d}s = \text{d}r$, and the small strain gives $u/R \ll 1$ ($r\approx R$).
With the strains $\epsilon_{s} \approx \partial{u}/\partial{R}$ and $\epsilon_{\theta} = u/R$, the momentum equation in the radial direction can be simplified to:
\begin{equation}
    \frac{1}{c^{2}}\frac{\partial^2 u}{\partial t^2} = \frac{1}{R}\frac{\partial}{\partial R}(R\frac{\partial{u}}{\partial{R}}) - \frac{u}{{R}^2},
    \label{equ-L-wavefront}
\end{equation}
where the wave speed $c=\sqrt{{2G/((1-\nu)\rho_m)}} = \sqrt{{4G/\rho_m}}$ is only related to the properties of the membrane.
Here we use the stress-strain relation of the membrane in the small-strain regime, \textbf{$\sigma_{s} = 2G/(1-\nu) (\epsilon_{s} + \nu\epsilon_{\theta})$ and $\sigma_{\theta} = 2G/(1-\nu) (\epsilon_{\theta} + \nu\epsilon_{s})$}, where the plane stress condition is used.
The propagation of the wavefront at a constant speed $c$ is consistent with the experimental results.

\noindent
{\it Wave speed at finite stretch.} \eqref{equ-L-wavefront} is the small-strain limit. At finite stretch the longitudinal speed remains well defined but is no longer a material constant. For a disturbance travelling along $s$ with the hoop stretch held fixed, the momentum balance per unit reference length gives $\rho_m c^2(\lambda_s,\lambda_\theta)=H^{-1}\,\partial\mathcal{N}_s/\partial\lambda_s|_{\lambda_\theta}$, where $\mathcal{N}_s=\lambda_\theta T_s$ is the meridional tension per unit undeformed width and $H$ the undeformed thickness. Along the principal axes this is the longitudinal eigenvalue of the acoustic tensor of the deformed sheet. For a neo-Hookean sheet, $\rho_m c^2=G\,(1+3\lambda_s^{-4}\lambda_\theta^{-2})$, which equals $4G$ at $\lambda_s=\lambda_\theta=1$ and decreases towards $G$ with stretch. These are speeds in the reference configuration. Relative to the stretched material they are multiplied by $\lambda_s$. For the Gent material, strain stiffening reverses the trend and the local speed rises steeply as the locking stretch is approached. In the main text we use the small-strain value $c=\sqrt{4G/\rho_m}$ as a reference speed. It is the speed of the leading edge of the longitudinal disturbance, which always propagates into undeformed film and carries small strain, and the measured front speed is consistent with it ($c\simeq4.8$~m/s in Fig.~1e of the main text, against $\sqrt{4G/\rho_m}\approx4.9$~m/s for $G=6.3$~kPa), justifying the use of linear wave speed in estimating the dimensionless parameter $t_c/t_i$.

\section{Coupled dynamics: Rayleigh-Plesset approach}
\label{sec:RP}
To better understand the coupled dynamics between the membrane and the fluid, we consider the membrane as an infinitely-thin interface ($z = w(r,t)$) with local tension.
As the liquid is initially still and irrotational before the impact, we can define a velocity potential $\phi$ ($\textbf{U} = \nabla \phi$) that satisfies the continuity equation:
\begin{equation}
\nabla^2 \phi = 0.
\end{equation}
Note that to avoid confusion with the membrane's radial coordinate $r$ in the deformed frame, we use $\varrho$ to denote the radial coordinate in the flow field. The liquid-membrane interface is therefore defined by $\varrho = r$.
As the Reynolds number is large, the flow can be described by the Euler equation.
Thus, we have:
\begin{equation}
\frac{\partial (\nabla \phi)}{\partial t} + \frac{1}{2} \nabla (\nabla \phi \cdot \nabla \phi) = -\frac{1}{\rho} \nabla p - g \nabla z.
\end{equation}
By integrating this equation from the interface ($\varrho=r$) to a position far from the cavity ($\varrho=\varrho_{\infty}$) at the same height \( z \), we obtain:
\begin{equation}
\left( \frac{\partial \phi}{\partial t} + \frac{1}{2} \nabla \phi \cdot \nabla \phi \right) \Big|_{\varrho=r} = \frac{P_{r} - \rho_{w} g z}{\rho_{w}},
\label{eq_boundary_condition}
\end{equation}
where $P_r$ is the pressure jump across the interface due to the membrane tension.
Two characteristics greatly simplify our analysis in the fast-impact ($t_c/t_i>1$) regime: Firstly, the cavity is slender and its meridional slope $\alpha(s)$ remains close to $\pi/2$. Secondly, our particle image velocimetry (PIV) measurements confirm that the nature of the flow is primarily radial (see Fig.3(a) of main paper). Thus, we may simplify $\hat{\mathbf{n}}\simeq -\hat{\mathbf{e}}_{\rho}$ and $\hat{\mathbf{t}}\simeq \hat{\mathbf{e}}_{z}$ and consequently, $P_n\simeq -P_r$.
Note that \eqref{eq_boundary_condition} is indeed the dynamic boundary condition of the membrane interface, and the hydrodynamic pressure due to the airflow is neglected.
The mass conservation gives $\varrho U_{\varrho} = r\dot r$, which suggests a velocity potential~\cite{besant1859treatise,Rayleigh01081917}:
\begin{equation}
\phi =
\begin{cases}
    r \dot{r} \ln \left(\varrho/\varrho_{\infty}\right), & r < \varrho < \varrho_{\infty} \\
    0, & \varrho > \varrho_{\infty}
\end{cases}
\end{equation}
where the $\varrho_{\infty}$ is a function of time and can be estimated based on the conservation of the kinetic energy for the radial motion of the liquid layer with thickness $\text{d}z$~\cite{duclaux2007dynamics,aristoff2009water}, that is:
\begin{equation}
E_f = \frac{1}{2} \int_{r}^{\varrho_{\infty}} 2\pi \rho_{w}U_{\varrho}^{2} \varrho  \text{d}\varrho \text{d}z
=
\pi \rho_{w} \dot{r}^{2} r^{2} \ln\!\left(\varrho_{\infty}/r\right) \text{d}z.
\end{equation}
We assume $E_f \approx \pi \rho_{w} r^2 \dot r^2 \text{d}z$, which leads to $\ln \left(\varrho_{\infty}/r\right) \approx 1$ and thus $\varrho_{\infty} \approx 2.7 r$.
Thus, we get the dimensionless dynamic equation of the flow:
\begin{equation}
 \frac{3}{2} \dot{\tilde{r}}^2 + \tilde{r} \ddot{\tilde{r}}  = - \tilde{P_{r}} + \frac{1}{Fr} \tilde{z},
 \label{eq_cavity_wall}
\end{equation}
where the characteristic length scale and time scale are $R_{b}$ and $R_{b}/V$, respectively, and the two important dimensionless numbers are the dimensionless pressure term due to the tension in the membrane and the Froude number:
\begin{equation}
\tilde{P_{r}} = \frac{P_{r}}{\rho_{w} V^2}, \quad Fr = \frac{V^2}{g R_{b}},
\end{equation}
Note that $Fr$ is a constant, but $\tilde{P_{r}}$ varies with time and depth due to the change in the local tension of the membrane, which is different from the classical free-surface water entry.
According to the experimental observation, we assume that the contact line remains near the equator of the sphere $\tilde{r}(\tilde{t}=0) = 1$,
the initial radial velocity of the membrane interface is given by $\dot{\tilde{r}}(\tilde{t}=0) = V(\tilde{z})/(V \tan \alpha_0)$, where $V(\tilde{z})$ is the vertical velocity of the ball at $\tilde{z}$ and $\alpha_0$ is the effective contact angle.
At a given \( \tilde{z} \), we can integrate the equation to get
\begin{align}
\dot{\tilde{r}}^2 = \frac{1}{\tilde{r}^3} \left[ C_{\alpha} {\tilde{V}}^{2}(z) - \frac{2}{3} \frac{\tilde{z}}{Fr}\right]
+ \frac{2}{3} \frac{\tilde{z}}{Fr} - \frac{2}{\tilde{r}^3} \int_{0}^{\tilde{t}} \tilde{P_{r}} \, {\tilde{r}}^{2} \, \dot{\tilde{r}} \, d\tilde{t},
\label{eq-RP2}
\end{align}
where $C_{\alpha} = {1/\tan}^{2} \alpha_0 $, and the position of the interface at time \( \tau \) is determined by integrating \eqref{eq-RP2} from \( \tilde{t}=0 \) to $\tilde{t} = \tau - \tilde{t}(\tilde{z})$, the time from the ball passing through the position $\tilde{z}$.
Based on the Gent model, the integral term involving $\tilde{P_{r}}$ becomes:
\begin{align}
&\int_{0}^{\tilde{t}}
\frac{1}{\rho\,V^{2}}
\Bigl[
  T_s\,\frac{\partial\alpha}{\partial s}
    + T_\theta\,\frac{\sin\alpha}{r}
\Bigr]
\,{\tilde{r}}^{2}\,\dot{\tilde{r}}\,\mathrm{d}\tilde t\\
&=
\frac{GH}{\rho\,V^{2}}
\int_{0}^{\tilde{t}}
\Bigr\{ \Bigl[
  \lambda_{2}^{2}
  \;-\;
  (\lambda_{1}\lambda_{2})^{-2}
\Bigr]
\frac{k(I_{1})}{\lambda_{1}\lambda_{2}} \frac{\partial\alpha}{\partial s}
-\,
  \bigl[\lambda_{1}^{2} - (\lambda_{1}\lambda_{2})^{-2}\bigr]
  \;
  \frac{ k(I_{1})}{\lambda_{1}\lambda_{2}} \frac{\sin\alpha}{r}
\Bigr\}
\,{\tilde{r}}^{2}\,\dot{\tilde{r}}\,\mathrm{d}\tilde t
.
\end{align}
where $\lambda_{1}, \lambda_{2}$ are the radial and circumferential stretches, and $k(I_1) = 1/(1 - (I_1 - 3)/J_m)$ is a function of $I_1$ and $J_m$.
This integral term involving $\tilde{P_{r}}$ is calculated based on the experimental measurements of local stretching in the membrane.
The dynamic equation of the membrane interface is solved independently for each depth $\tilde{z}$, and the resulting curves are assembled into the full membrane profile at successive time steps.
The numerical integration of the cavity-radius ODE is carried out using in-house MATLAB code with the built-in Runge-Kutta solver (ode45).

\section{The transverse wave}
\label{sec:transverse}
\begin{figure*}[!htb]
	\centering
	\includegraphics[width = 0.9\textwidth]{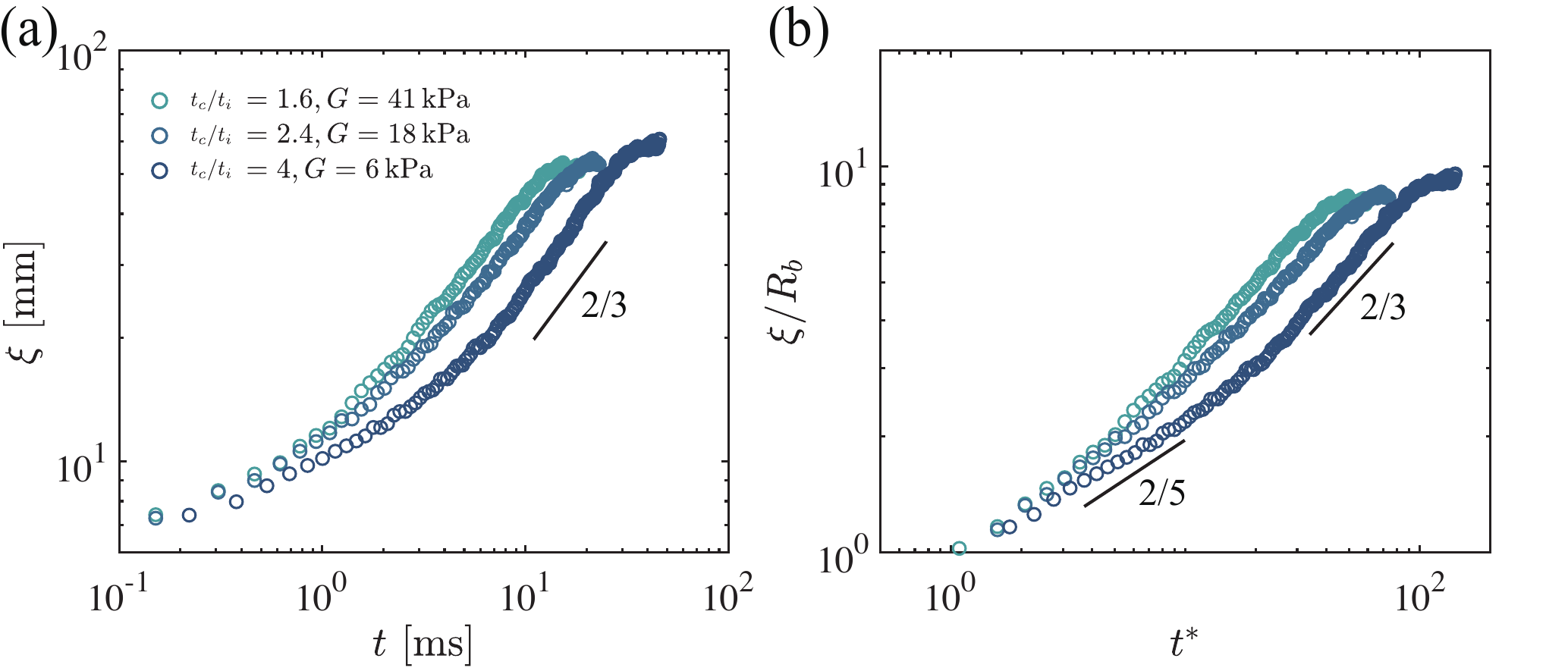}
	\caption{
 (a) The radial position of the transverse wavefront $\xi$ versus time $t$ during the impact on the membrane at various $t_c/t_i$.
 Here $V=20\,\mathrm{m/s}$ and $R_{b} = 6.35 \mathrm{mm}$.
 Three kinds of membranes with different thinner fractions ($C_{t} = 0\%, 20\%, 50\%$) are used here to obtain different $t_c/t_i$.
 (b) The normalized plot of wavefront position versus time with the same data in (a). Here $t^* = t/(R_{b}/V) + C_{0}$.}
	\label{fig_SM_T_wave_G}
\end{figure*}
In experiments at large $t_c/t_i$, we observed that the position of the transverse wavefront versus time shows a $2/5$ scaling in short times after impact, and then transitions to the $2/3$ scaling in the large-time regime (Fig.~\ref{fig_SM_T_wave_G}).
The $2/5$ scaling has already been observed in the bending (flexural) waves that propagate on the elastic thin sheet floating on the water surface~\cite{domino2018dispersion}.
However, we will show that the current $2/5$ scaling for the position of the transverse wave is actually the result of an inertia-force-driven flow, instead of the propagation of the bending wave.

\begin{figure*}[!htb]
	\centering
	\includegraphics[width = 0.9\textwidth]{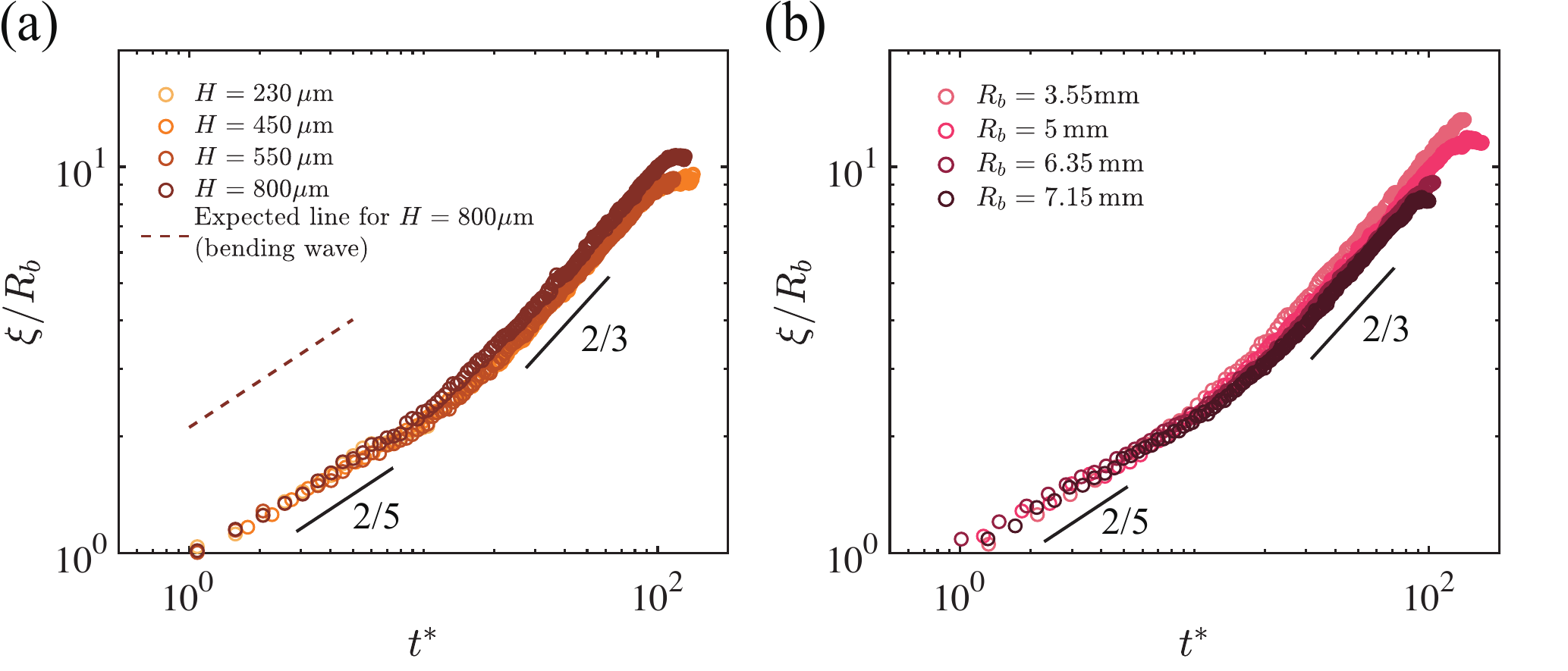}
	\caption{
 (a) The transverse wavefront versus time during the impact on the membrane with various thicknesses $H$ at $t_c/t_i = 4$.
 The dashed line shows the expected result based on the bending-wave model for the case $H=800\,\mu\mathrm{m}$.
 Note that the membrane in the case $ H=230\,\mu\mathrm{m}$ is broken due to the impact after around $t^{*} = 10$, and only the data points at $t^{*} < 10$ are shown in the plot.
 Here $V=20\,\mathrm{m/s}$, $R_{b} = 6.35 \mathrm{mm}$, and $G = 6.3\,\mathrm{kPa}$
 (b) The transverse wavefront versus time for balls with various $R_{b}$.
 Here $V=20\,\mathrm{m/s}$, $ H=450\,\mu\mathrm{m}$ and $G = 6.3\,\mathrm{kPa}$.
}
	\label{fig_SM_T_wave_1}
\end{figure*}

\noindent
{\it The bending wave:} the dispersion relation for the bending wave that propagates at the surface of a floating elastic sheet in the deep water approximation writes~\cite{domino2018dispersion}
\begin{equation}
    \omega \simeq (B/\rho_{w})^{1/2}\, k^{5/2},
\end{equation}
where $\omega$ is the angular frequency, $k = 2\pi/\lambda$ is the wave
number, and the bending modulus is $B = EH^3/[12(1 - \nu^2)] = GH^3/3$.
Thus, the phase velocity $v_g = \omega/k = \sqrt{B/\rho_{w}}  k^{3/2}$ only depends on the properties of the sheet and the wave number $k$. Assuming that the wave packet is localized in space ($ k\sim 1/\xi$) and the wavefront moves outward at speed $v_g \sim  \mathrm{d}\xi/\mathrm{d}t$, we obtain
\begin{equation}
\xi \sim \left(\sqrt{\frac{B}{\rho_{w}}} t \right)^{2/5}
= \left(\frac{GH^3}{3\rho_{w}} \right)^{1/5} t^{2/5},
\end{equation}
where the prefactor $[GH^3/(3\rho_{w})]^{1/5}$ only depends on the properties of the membrane.
To investigate this, we varied the thickness from $H = \SI{230}{\micro\meter}$ to $H = \SI{800}{\micro\meter}$ in experiments.
As the largest ratio of thickness is $3.5$, the expected ratio of the data in the $2/5$-scaling regime should be $2.1$ (see the brown dashed line in Fig.~\ref{fig_SM_T_wave_1}(a)).
However, the experimental results clearly show that the wavefront positions at different thicknesses of the membrane collapse to the same $2/5$ scaling (Fig.~\ref{fig_SM_T_wave_1}(a)). Since $B \propto H^3$, this thickness range spans a 42-fold change in the bending modulus. A bending wave would therefore separate the curves clearly, which is not observed.
In addition, the regime of the bending wave requires that the wave number term of the bending wave is dominant when compared to that of the gravitational wave and tension wave~\cite{domino2018dispersion}, i.e., $1/\xi \geq \sqrt[4]{\rho g / B}$ and $1/\xi \geq \sqrt{T / B}$.
With typical experimental results, the expected wavefront position should be $\xi \leq \sqrt[4]{B / \rho_{w} g} \approx 2~\mathrm{mm}$ and $\xi \leq \sqrt{B / T} \approx 0.2~\mathrm{mm}$, which is much smaller than the experimental results in the range of $2/5$ scaling.
Thus, the bending wave cannot explain the $2/5$ scaling of the propagation of the transverse wavefront.

\noindent
{\it The inertia-force-driven flow:} in a short time after impact, the propagation of the transverse wave can be characterized by the evolution of the membrane interface at $\tilde{z}=0$, that is, \eqref{eq-RP2}.
As gravity can be neglected, the contribution of tension in the soft membrane is negligible in a short time after impact at large $t_c/t_i$.
Thus, the inertial force dominates the dynamics of the radial expansion of the membrane interface, that is,
\begin{equation}
    \dot{\tilde{r}}^2 = C_{\alpha} {\tilde{V}}^{2}(\tilde{z}=0)/\tilde{r}^3,
\end{equation}
where $\tilde{r} = r/R_{b}$ and $\tilde{t} = t/(R_{b}/V)$.
The integration of the equation gives
\begin{equation}
    \tilde{r} = \left(\frac{5}{2\tan\alpha_0} \right)^{2/5}
\left( \tilde{t} + \frac{2}{5} \tan\alpha_0 \right)^{2/5}
= \left( \frac{1}{C_{0}} \right)^{2/5} {t^*}^{2/5}
\end{equation}
where $\tilde{V}(\tilde{z}=0) = 1$ is used and the constant $C_{0} = 2/5 \tan\alpha_0$ is related to the effective ``contact angle'' $\alpha_0$, and $t^* = \tilde{t} + C_{0}$.
As the experimental measurements give $\tan\alpha_0 = \tan 70^\circ \approx 2.75 $, we get $\tilde{r} = (0.91)^{2/5} \left( \tilde{t} + 1 \right)^{2/5} = (0.91)^{2/5}{t^*}^{2/5}$.
This model is found to agree well with the experiments (see Fig.~2(f) in the main manuscript) in the $2/5$-scaling regime at various parameters.
Note that we vary the impact velocity $V$, the radius of the ball $R_{b}$, the thickness of the membrane $H$, and the shear modulus of the membrane $G$.
The result of the effect of the ball size $R_{b}$ is shown in Fig.~\ref{fig_SM_T_wave_1}(b), which collapses to the same $2/5$ scaling and supports our model based on the inertia-force-driven flow.
In addition, we simulate the radial expansion of the membrane interface at $\tilde{z}=0$ with the contribution of the tension in the membrane, i.e.,
\begin{align}
\dot{\tilde{r}}^2 = \frac{1}{\tilde{r}^3}  C_{\alpha} {\tilde{V}}^{2}(z) - \frac{2}{\tilde{r}^3} \int_{0}^{\tilde{t}} \tilde{P_{n}} \, {\tilde{r}}^{2} \, \dot{\tilde{r}} \, d\tilde{t}.
\end{align}
The result shows a $2/5$ scaling in the short-time regime, which is in good agreement with the experiments (see the black dashed line in Fig.~2(f) in the main).
Note that the simulation is based on the contribution term of tension in the membrane with the following parameters: $t_c/t_i=2$, $V=10~\mathrm{m/s}$, $H=\SI{450}{\micro\meter}$, and $R_{b} = 6.35~\mathrm{mm}$.
Consequently, current experiments support the argument that the $2/5$ scaling of transverse wave propagation in short times can be explained by radial expansion of the membrane interface at $\tilde{z}=0$, which is dominated by the inertia force of the flow.

\section{Wrinkles}
\label{sec:wrinkles}
\begin{figure}[!htb]
	\centering
	\includegraphics[width = 1.0\textwidth]{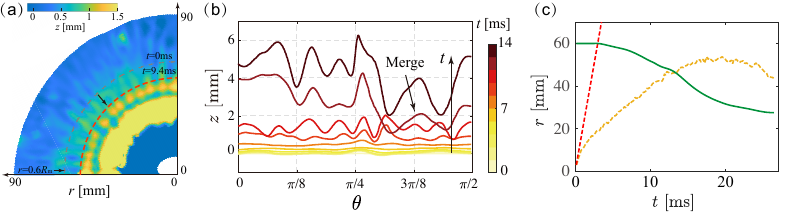}
	\caption{
 (a) The 2-dimensional surface plot of the membrane profile at $t=9.4$~ms.
 The color map shows the vertical position and is cut off for $z<-0.1$ and $z>1.5$ for a better illustration of the wrinkles.
 The gray dashed line shows the original position of material points at sample circle $R=0.6R_{m}$, while the red dashed line denotes the current position of the material points.
 Here $t_c/t_i = 0.8$.
 (b) A quarter of the circular profile of the membrane (vertical position $z$ versus time $t$) at the material-point circle $R=0.6R_{m}$.
 (c) The radial positions of the sample material-point circle $R=0.6R_{m}$ (green solid line), longitudinal wavefront (red dashed line), and transverse wavefront (yellow dashed line).
 The two cross points give the times when the longitudinal and transverse wavefronts arrive at the material-point circle ($R=0.6R_{m}$).
}
	\label{fig_SM_wrinkle}
\end{figure}
The inward radial movement of the material points yields compressive stress in the membrane area between the transverse and longitudinal waves, which finally introduces buckling instability and resulting wrinkles.
To better characterize these wrinkles, we select the material points along the circle at $R = 0.6R_{m}$ (undeformed frame) on the membrane and track the time evolution of the vertical displacement of these material points (Fig.~\ref{fig_SM_wrinkle}).
To determine the wrinkle property of the membrane, we compute the autocorrelation function (ACF) of the profile of vertical displacement.
As the peaks in the ACF correspond to periodic wrinkle structures, the mean angle distance between consecutive peaks $\langle\theta_{m}\rangle$ is used to calculate the number of wrinkles $N = 2\pi/\langle\theta_{m}\rangle$, which is confirmed by the result of the manual counting.
After the arrival of the longitudinal wavefront, the wrinkles appear and the number of them increases to a maximum quickly (see Fig.~2(g) in the main).
These wrinkle structures develop and merge as the membrane further radially moves inwards (Fig.~\ref{fig_SM_wrinkle}).
The wrinkle number only slightly decreases after the material-point circle reaches the transverse wavefront.
As wrinkles appear at a relatively large radius ($r > \xi$), we can neglect the effect of the curvature and consider the problem as the instability of an elastic beam with unit radial length under compression.
The dispersion equation is given by~\cite{Lindberg1965impact,vermorel2009impacts}:
\[
\omega^2 = \frac{k^2}{\rho}(\sigma_\theta + \frac{G h^2}{3} k^2).
\]
The buckling instability develops in the beam, and the critical wave number is
\[
k_{c} = \frac{1}{h} \left(\frac{3|\sigma_{\theta}|}{G }\right)^{1/2}
\]
Thus, the wrinkle number can be estimated as:
\[
N = \frac{r}{h} \left(\frac{3|\sigma_{\theta}|}{G }\right)^{1/2}
\]
Inserting the local stress $\sigma_{\theta}$ obtained from the experiments, we get $N = 43$, a number very close to the maximum number of wrinkles in experiments ($N=40$; see Fig. 2(g) in the main).
Note that the analysis here is based on the assumption that the stress-strain relation of the membrane is almost linear in the limit of small strains, where the buckling instability appears.

We point out that the above argument only gives a rough estimate of the wrinkle wavelength rather than the onset threshold, which may be material-specific, depending on the ratio of $\lambda_{\theta}/\lambda_s$, and the effective shear modulus $G_m$~\cite{patil2016instabilities, fu2019modeling}.

\section{The radius of membrane for projectile arrest in the slow-impact regime}
\label{sec:arrest}

In the slow-impact regime ($t_c/t_i \lesssim 0.5$), the membrane dynamics is dominated by a linear stress--strain relation, and the tension field can establish quasi-static equilibrium.
Projectile arrest requires the membrane radius $R_{m}$ to be comparable to or larger than the transverse-wavefront radial position $\xi$ when the projectile decelerates to zero velocity.
We therefore compare the transverse-wave propagation time to the membrane edge with the projectile deceleration time.
Previous studies in the slow-impact regime have shown that the transverse wavefront in a floating elastic sheet follows $\xi(t)\sim(\sigma_{st}/\rho_f)^{1/3}t^{2/3}$, where $\sigma_{st}$ is the local membrane tension at the wavefront, playing a role analogous to surface tension in liquid impact~\cite{duchemin2014impact,vandenberghe2016impact}.
The same $2/3$ scaling is observed in the present hyperelastic membranes at later times after impact.
Setting $\xi(\tau_t)\sim R_m$ gives the transverse-wave time scale $\tau_t\sim(\sigma_{st}/\rho_f)^{-1/2}R_m^{3/2}$.
The vertical motion of the projectile is governed by $m_b d^2z/dt^2=F_m$, where $m_b\sim \rho_b R_b^3$ is the mass of the projectile and $F_m$ is the force exerted by the membrane on the projectile.
Gravity and hydrodynamic drag are neglected because they are small compared with $F_m$.
In the slow-impact regime with a linear stress--stretch (Hookean) behavior, previous work showed that the membrane force can be written as $F_m\approx -k_0Yz$, where $k_0$ is an order-one geometric constant and $Y=EH/(1-\nu^2)=2GH/(1-\nu)$ is the stretching modulus~\cite{vandenberghe2016impact}. This gives the characteristic deceleration time $t_b\sim(m_b/k_0Y)^{1/2}$.

The ratio between the transverse-wave propagation time and the projectile deceleration time is then given by $\tau_t/t_b \sim [(Y\epsilon_{st}/\rho_f)^{-1/2}R_m^{3/2}]/(m_b/k_0Y)^{1/2} \sim (R_m/R_b)^{3/2}(\rho_f/\rho_b)^{1/2}We^{-1/6}$, where $\sigma_{st}=Y\epsilon_{st}$ and the strain at the wavefront follows $\epsilon_{st}\sim We^{1/3}$~\cite{vandenberghe2016impact}.
The arrest of the projectile requires $\tau_t > t_b$, giving $R_m > R_b [(\rho_b / \rho_f) We^{1/3}]^{1/3}$.

\FloatBarrier

\end{document}